\documentclass[12pt,english]{article}
\usepackage[T1]{fontenc}
\usepackage[utf8]{inputenc}
\usepackage[margin=1in]{geometry}
\usepackage{amsmath,amssymb,amsthm}
\usepackage{graphicx,float,caption,subcaption}
\usepackage{setspace,enumitem,xcolor,booktabs}
\usepackage[authoryear]{natbib}
\usepackage{babel}
\usepackage{thmtools,thm-restate}
\usepackage[hidelinks]{hyperref}
\newtheorem{prop}{Proposition}
\newtheorem{lem}{Lemma}
\newtheorem{defn}{Definition}

\newtheorem{cor}{Corollary}
\newcommand{\w}{w}
\newcommand{\z}{z}

\newcommand{\rx}{r^x}
\newcommand{\emer}{\epsilon}
\newcommand{\emerbound}{\zeta}
\newcommand{\EmerCost}{\Pi}

\newcommand{\floatfoot}[1]{\caption*{#1}}
\begin{document}
\title{The Organization of Reserve Capacity\thanks{%
Part of the analysis in this paper previously appeared in the 2022 working paper, ``Monetary Policy and Liquidity
Management with an Endogenous Interbank Network'' (PUC-Rio, Texto para Discuss\~ao No.~693).}}
\author{Luiz Carpizo\thanks{Department of Economics, Stanford University, Email: lcarpizo@stanford.edu.} \quad{} Timo Hiller\thanks{Department of Economics, PUC-Rio, Email: timo.hiller@econ.puc-rio.br.}}

\date{\today}

\maketitle
\begin{abstract}
We study a model in which organizations jointly choose reserve capacity and directed relationships that provide access to others’ reserves. Every strict Nash equilibrium has a core-periphery structure in which core organizations hold more reserves and peripheral organizations rely more heavily on access to others. In a weighted-star equilibrium, a higher return to ordinary activity can raise aggregate reserves even as every organization becomes more exposed to shortages. When access relationships adjust, the optimal reserve subsidy can be higher or lower than when link weights are fixed. Applications include hospital surge planning, emergency-response systems, and decentralized inventory management.
\noindent \vspace{0in}

\
\textbf{Keywords:} endogenous network formation; reserve capacity; emergency response; lateral transshipment; optimal subsidies \
\\
  \indent\textbf{JEL Codes:} C72, D85, L14, H23\

\end{abstract}

\section{Introduction}
In many settings, organizations must decide how many resources to devote to covering local surges of demand and how much to rely on support from others. This matters because the ability to respond to local spikes depends not only on how many resources are available in the aggregate, but also on where they are held and who can access them when needed. Hospitals, for example, plan internal surge capacity
\citep{hasan2023} and participate in inter-hospital transfer
networks \citep{tsai2023}.\footnote{We have in mind capacity- or surge-driven transfers rather than routine referrals.} The same pattern appears in emergency-response systems more broadly, such as among fire departments and emergency medical service providers, each of which maintains its own capacity while also relying on support from similar organizations when local needs intensify \citep{fema2012ems,fema2017nims}. The same tradeoff arises in decentralized inventory management with lateral transshipments, where firms hold stock locally but can also obtain supply from other firms when shortages arise \citep{paterson2011}.

This paper studies a model of endogenous network formation in which organizations allocate resources between ordinary use and reserve capacity, and establish directed access relationships that may vary in their strength. Reserve capacity allows organizations to absorb local shortfalls, but ties up resources that could otherwise be allocated to ordinary use. Directed access relationships allow organizations to draw on reserve capacity held by others, but they are costly to establish and to use. We focus on rare local events, modeled as demand shocks that hit one organization at a time. We thereby abstract from simultaneous requests for the same reserve capacities. Unmet local demand is assumed to incur a cost proportional to the shortfall. Organizations face a joint choice over internal reserve capacity and external access to reserves held by others. Access relationships are more valuable when they connect to organizations that hold more reserve capacity, while access to others' reserves reduces the incentive to hold reserves. Thus, equilibrium jointly determines both the allocation of reserve capacity across organizations and the structure of access relationships.

This interaction yields a sharp equilibrium characterization. Strict Nash equilibria exhibit core-periphery networks in which core organizations hold more reserve capacity, while peripheral organizations rely more heavily on access to others. The intuition is that organizations with higher reserve capacity are more attractive to establish relationships with, while organizations that rely more on access relationships optimally hold less reserve capacity themselves.
As a result, decentralized relationship choices concentrate on organizations with higher reserve capacity, endogenously generating a core-periphery structure among ex ante identical organizations. In comparative statics, changes in fundamentals affect not only reserve choices but also the pattern of access relationships, and this interaction shapes how organizations respond in equilibrium. The analysis therefore explains not only how much reserve capacity is held in equilibrium, but also how it is distributed across organizations and how access is organized. Endogenous access also separates aggregate reserve holdings from organizations’ total available capacity. Within weighted-star equilibria, a marginal increase
in the return to ordinary activity can raise aggregate reserves
while reducing every organization's total available reserve capacity.
Peripheral organizations replace lost access with additional own
reserves, but this replacement is insufficient to prevent greater
exposure to shortages.

We then use the model to study policy and characterize the optimal uniform per-unit subsidy to reserve capacity when access relationships adjust endogenously. The endogeneity of the network creates an additional policy margin: subsidies can crowd out access relationships or reinforce them. As a result, the optimal subsidy can be either higher or lower than in a fixed-network benchmark: under the conditions of Proposition~\ref{prop:subsidy-comparison}, it is weakly lower if, at the benchmark optimum, the subsidy weakens equilibrium access relationships and their weight is no higher than the benchmark weight, and weakly higher under the reverse conditions.\footnote{The derivative comparison applies when the benchmark optimum lies below the upper endpoint of the selected star branch, using a right derivative at zero.} Moreover, under relevant conditions, the optimal subsidy decreases in the cost of unmet local demand. 

The paper relates to the literature on endogenous network
formation \citep{jacksonwolinsky1996,balagoyal2000}, and in
particular to models in which agents choose a costly effort
and links that give access to others' effort.
In a local public-good model of information acquisition,
\citet{galeotti2010} show that strict equilibria exhibit a
core-periphery structure. \citet{kinatedermerlino2017} extend
the analysis to heterogeneous agents, obtaining different
hierarchical network structures depending on the source of
heterogeneity, while \citet{kinatedermerlino2022} allow for
weighted links and characterize core-periphery structures
among players exerting positive effort.\footnote{A related literature studies informal risk sharing
in networks, where links sustain ex post transfers or mutual
insurance after shocks are realized
\citep{bramoullekranton2007rs,ambrusmobiusszeidl2014,ambruselliott2021}.
Our focus is different: organizations choose reserve capacity
ex ante, and links determine who can access those reserves
when a local shortfall occurs.}
Our model microfounds the joint choice of reserves and access
through localized demand shocks: organizations choose reserve
capacity and access relationships before shocks occur, and
incur costs when drawing on external reserves.
Own capacity therefore reduces expenditure on external
support even after access has been established, making own
and accessible reserves imperfect substitutes.
These features lead to differences in equilibrium
characterization despite the shared core-periphery structure.
In particular, our model supports strict weighted-star
equilibria in which peripheral organizations hold positive
own reserves and choose interior access weights.
We also study how endogenous access relationships affect
a funding authority's optimal reserve subsidy.

Turning to the paper's applications, we relate to research on hospital transfers, emergency-response coordination, and lateral transshipment. In hospitals, transfer networks can exhibit pronounced structural asymmetries: nationwide emergency-department transfers in Taiwan exhibit a multiple hub-and-spoke, regionalized pattern \citep{tsai2023}, while critical-care and emergency-general-surgery transfers tend to flow toward hospitals with greater resources or capabilities \citep{iwashyna2009,teng2021}. Interhospital patient-transfer networks have also been found to exhibit a core-periphery structure \citep{lomipallotti2012}. In emergency-response systems, empirical studies likewise document core-periphery organization in interorganizational response networks \citep{chen2020,ku2024};
\citet{hu2022systematic} provide a broader review of empirical emergency-management network research. In lateral transshipment, firms
combine local inventories with the possibility of obtaining supply from other locations when shortages arise. Much of this literature takes the set of locations and transshipment opportunities as given and studies inventory and transshipment decisions \citep{paterson2011}; for example, \citet{rudi2001} analyze a two-location system. A notable exception is the theoretical analysis of Fang and Cho \citeyearpar{fangcho2014}, who study the stability and endogenous formation of inventory-transshipment networks. In their model, the relevant network is formed after uncertainty is resolved and governs ex post transshipment. By contrast, our paper treats access relationships themselves as ex ante strategic objects: they are organized before needs are realized and shape incentives to hold reserve capacity. 

The remainder of the paper is organized as follows. Section 2 presents the model. Section 3 characterizes equilibrium reserve capacity choices and network structure, and shows that strict equilibria exhibit a core-periphery architecture. We then turn to comparative statics, focusing first on the weighted-star case and then discuss how the insights extend to equilibria with multiple core organizations. Section 4 analyzes policy and characterizes the optimal subsidy to reserve capacity when access relationships adjust endogenously. Section 5 concludes.

\section{Model Description}

\subsection{Environment}

There are $n\geq 3$ organizations, indexed by $N=\{1,\dots,n\}$. Each organization $i$ has a total amount of resources $\w_i>0$, which can be allocated either to ordinary use or to reserve capacity. Each unit allocated to ordinary use generates a benefit $\rx>0$. Resources allocated to reserve capacity yield no immediate benefit, but can be used to meet demand generated by a local shock. Let $\z_i\geq 0$ denote organization $i$'s reserve capacity.

Organizations can also establish access relationships. Organization $i$'s access relationships are represented by $\mathbf{g}_{i}=(g_{i,1},\dots,g_{i,n})\in G_i=[0,1]^n$, and the resulting access network is denoted by $\mathbf{g}=(\mathbf{g}_1,\dots,\mathbf{g}_n)$. We assume that $g_{i,i}=0$ for all $i\in N$. We say that organization $i$ has access to organization $j$ if $g_{i,j}>0$. When convenient, we refer to $g_{i,j}$ as a link. The network is weighted: the value of $g_{i,j}$ captures the intensity of the access relationship and determines how much of $j$'s reserve capacity can be used by $i$. The network is directed, since $i$ may have access to $j$ without $j$ having access to $i$, i.e. access relationships need not be reciprocal. The network is empty, denoted by $\mathbf{g}^e$, if $g_{i,j}=0$ for all $i,j\in N$. We also define the associated undirected network $\overline{\mathbf{g}}$ by $\overline{g}_{i,j}=\max\{g_{i,j},g_{j,i}\}=\overline{g}_{j,i}$.

An access relationship allows an organization to draw on reserve capacity held by others. More precisely, if organization $i$ establishes a link $g_{i,j}\in[0,1]$ to organization $j$, then $i$ can access up to a fraction $\psi g_{i,j}$ of organization $j$'s reserve capacity, where $\psi\in(0,1]$. Therefore, $\psi$ captures the baseline transferability of reserve capacity across organizations. The total amount of reserve capacity accessible to organization $i$ through the network is
\[
y_i(\mathbf{z}_{-i},\mathbf{g}_i) \equiv \sum_{j\in N}\psi g_{i,j}z_j.
\]
This formulation makes external support depend jointly on the access relationships chosen by $i$ and the reserve capacity held by other organizations. Throughout the paper, $y_i$ denotes this accessible reserve capacity. Establishing and maintaining access relationships is costly. If organization $i$ establishes a link $g_{i,j}\in[0,1]$, it pays a linear relationship cost $\tilde{\kappa}g_{i,j}$, where $\tilde{\kappa}>0$.

Demand shocks are localized. A single organization is randomly hit by a shock. Since no other organization experiences a shock at the same time, the reserve capacity available through the network is determined by the shocked organization's access relationships and by the reserve capacity held by the organizations to which it has access. Let $\epsilon\geq 0$ denote the size of the shock, distributed according to the cumulative distribution function $F$. We assume that shocks are bounded above by an organization's total resources, so that any organization can, in principle, self-insure fully by choosing $\z_i=\w_i$. Let $\zeta$ denote the largest possible shock and assume that
$\zeta\leq\min_{j\in N}\w_j$. Together with the maintained payoff assumptions introduced below, this condition allows us to focus on equilibria in which every organization allocates some resources to ordinary use.

Using reserve capacity obtained through an access relationship entails a constant marginal access cost $c>0$. This cost captures the logistical, administrative, or transactional burden of mobilizing reserve capacity held by another organization. We assume that the access cost is borne by the organization obtaining the resources, either directly or after being passed on by the provider.

Finally, organization $i$ incurs a shortage cost $\gamma>c$ for each unit of demand that remains unmet after using its own reserve capacity and any reserve capacity obtained through the network. The assumption $\gamma>c$ ensures that, whenever external reserve capacity is available, drawing on reserve capacity through the network is less costly than leaving demand unmet.

\subsection{Applications and Model Interpretation }

The formal analysis can be read independently of this subsection; the discussion here maps the model's main primitives into the motivating applications.

In hospitals, reserve capacity corresponds to resources used to expand treatment when patient volume rises abruptly due to emergencies or disasters, including staff, space, supplies, and organizational arrangements needed to accommodate surges \citep{petanidis2025,hasan2023}. In emergency-response systems, personnel, vehicles, equipment, and other response resources are used in day-to-day operations, but must also be planned, positioned, and managed so that they remain available for mobilization when local needs increase \citep{fema2012ems,fema2017nims}. In lateral transshipment settings, reserve capacity corresponds to additional inventory kept on hand so that it is available when local demand spikes \citep{paterson2011,rudi2001}.

Access relationships also have natural counterparts in these applications. In hospitals, they are transfer or referral arrangements through which patients can be directed to providers with available capacity \citep{tsai2023}. In emergency-response systems, they correspond to operational support arrangements through which personnel, vehicles, equipment, or other resources can be mobilized across organizations \citep{fema2012ems,fema2017nims}. In lateral transshipment settings, they take the form of transshipment agreements through which inventory at one location can be made available to another \citep{paterson2011,rudi2001}. Weighted links allow for access relationships that may differ in intensity and the parameter $\psi$ captures how effectively reserve capacity held elsewhere can be made usable once an access relationship exists.

The model distinguishes between the cost of creating access to the reserves of others and the cost of using it. The relationship cost $\tilde{\kappa}$ captures the administrative and organizational cost associated with creating access relationships and is incurred ex ante, before a shock is realized.
The access cost $c$ is incurred ex post when reserve capacity is obtained through the network. In the applications, this corresponds to transport and handoff costs in hospitals, mobilization costs in emergency-response systems, and logistics costs in lateral transshipment settings.

The shock assumptions capture rare, localized events rather than system-wide disruptions: local mass-casualty incidents or temporary provider-specific surges in hospitals; sudden local increases in emergency demand in emergency-response systems; and local demand spikes at an individual location in lateral transshipment settings.

Finally, the shortage cost captures the consequences of unmet demand. In hospitals, it corresponds to delayed or foregone care \citep{zarka2021}. In emergency-response systems, it corresponds to longer response times or reduced incident coverage \citep{fema2012ems,fema2017nims}. In lateral transshipment settings, this corresponds to stockout
or backorder costs \citep{paterson2011}.

\subsection{Strategies, Timing, and Payoffs}

An organization $i$'s set of strategies is given by $S_{i}=[0,\w_{i}]\times G_{i}$.
A strategy profile $\mathbf{s}_{i}=(z_{i},\mathbf{g}_{i})\in S_{i}$
specifies the amount of reserve capacity that player $i$ holds, $z_{i}$,
and its linking behavior $\mathbf{g}_{i}$. The set of strategies
of all agents is $S=S_{1}\times S_{2}\times...\times S_{n}$. Defining
$\mathbf{z}=(z_{1},z_{2},...,z_{n})$, a strategy profile $\mathbf{s}=(\mathbf{z},\mathbf{g})\in S$
then specifies each agent's own reserve capacity, $z_{i}$, and links,
$\mathbf{g}_{i}$.

\medskip{}

Players choose their strategies simultaneously. Subsequently, a player is chosen with probability $1/n$ to be hit by the shock and $\emer$ is realized. If organization $i$ is selected, its own reserve capacity $z_i$ is used first, at no additional cost. Any remaining demand is met using accessible reserve capacity $y_i$ at marginal cost $c$. If the shock exceeds $z_i+y_i$, the residual unmet demand is penalized at marginal cost $\gamma$, with $\gamma>c$. Thus, the realized cost of a shock to organization $i$ is zero if $\emer\le z_i$, equals $c(\emer-z_i)$ if $z_i<\emer\le z_i+y_i$, and equals $cy_i+\gamma(\emer-z_i-y_i)$ if $\emer>z_i+y_i$.

The expected loss conditional on organization $i$ being hit is
\begin{equation}\label{eq:exact-loss}
\begin{split}
\widehat{\EmerCost}_i(z_i,y_i)={}&
\int_{\min\{z_i,\emerbound\}}^{\emerbound}
c\min\{\emer-z_i,y_i\}\,dF(\emer)\\
&+\int_{\min\{z_i+y_i,\emerbound\}}^{\emerbound}
\gamma(\emer-z_i-y_i)\,dF(\emer).
\end{split}
\end{equation}
The first term is the expected cost of obtaining reserve capacity through the network, while the second term is the expected shortage cost from unmet demand.

The corresponding expected payoff is
\begin{equation}\label{eq:economic-payoff}
\hat u_i(z_i,\mathbf g_i)=r^x(w_i-z_i)
-\frac{1}{n}\widehat{\EmerCost}_i(z_i,y_i)
-\tilde{\kappa}\sum_{j\in N}g_{i,j}.
\end{equation}
The first term is the return from resources allocated to ordinary use, while the last term is the cost of maintaining access relationships.

For the analysis, we assume
$\epsilon\sim\mathcal U[0,\zeta]$, with
$0<\zeta\le\min_i w_i$.\footnote{Uniformity yields a
linear-quadratic representation of payoffs, facilitating explicit equilibrium and policy analysis.
For common shock distributions with continuous, strictly
positive densities on the same bounded support, the complete
core-periphery characterization of strict equilibria continues
to hold, as do several comparative-static results within regions
where a strict weighted-star equilibrium exists.}
Define
\[
\beta=\gamma-nr^x,\qquad
\lambda=\gamma-c,\qquad
\kappa=n\zeta\tilde\kappa.
\]

We analyze an auxiliary game with the same players and strategy spaces and payoff
\begin{equation}\label{LQUtility}
u_i(z_i,\mathbf g_i)=
\emerbound\beta z_i
-\frac{\gamma}{2}z_i^2
-\lambda z_i y_i
+\emerbound\lambda y_i
-\frac{\lambda}{2}y_i^2
-\kappa\sum_{j\in N}g_{i,j}.
\end{equation}
When $z_i+y_i\le\zeta$, multiplying the original expected payoff by a positive constant and adding a constant gives $u_i$. For $z_i+y_i>\zeta$, we use the same quadratic formula as an auxiliary expression, but this equality need not hold. Lemma \ref{PayoffDevEndoNet} shows that, under the maintained assumptions $r^x>0$, $\tilde{\kappa}>0$, and $\gamma>c>0$, the original and auxiliary network-formation games have identical best-response sets for every profile of opponents' strategies. Hence they have the same Nash equilibria and strict Nash equilibria.\footnote{Strategies with $z_i+y_i>\zeta$ remain feasible but cannot be best responses: an organization can reduce its own reserve capacity or access relationships and save costs without increasing its emergency costs. Thus, $z_i+y_i\le\zeta$ follows from optimal behavior rather than from a restriction on the strategy spaces.}

The parameter definitions imply $\gamma>\beta$ and $\gamma>\lambda>0$, inequalities that we use throughout the analysis. For the auxiliary payoff,
\[
\frac{\partial^2u_i}{\partial z_i\partial z_j}
=-\lambda\psi g_{i,j}\le0,\qquad j\ne i,
\]
with strict inequality when $g_{i,j}>0$.

Organization $i$'s reserve-capacity best response given accessible outside reserves $y_i$ is
\begin{align}
z_i(y_i)
&=\max\left\{0,\frac{\emerbound\beta-\lambda y_i}{\gamma}\right\}.
\label{BRF}
\end{align}

The upper bound on own reserve capacity is nonbinding:
since $y_i\ge0$ and $\beta<\gamma$,
\[
0\le z_i(y_i)
\le\max\left\{0,\frac{\zeta\beta}{\gamma}\right\}
<\zeta\le w_i.
\]
Let $v(y_i)$ denote the value obtained by maximizing the auxiliary payoff before relationship costs over own reserve capacity, taking $y_i$ as given. Then
\begin{align*}
v(y_i)
&=\emerbound\lambda y_i-\frac{\lambda}{2}y_i^2
+\frac{\bigl(\max\{0,\emerbound\beta-\lambda y_i\}\bigr)^2}{2\gamma}.
\end{align*}
When $\zeta\beta-\lambda y_i>0$, optimal reserve capacity is positive and the value function simplifies to
\begin{align}
v(y_i)
&=\frac{\emerbound^2\beta^2}{2\gamma}
+\frac{\emerbound\lambda(\gamma-\beta)}{\gamma}y_i
-\frac{(\gamma-\lambda)\lambda}{2\gamma}y_i^2.
\label{ValueFSimplificada}
\end{align}
Over this range, $v(y_i)$ is strictly concave in $y_i$ and strictly increasing whenever $z_i(y_i)+y_i\le\emerbound$.

\section{Analysis}

\subsection{Equilibrium Characterization}

We first fix the access network and show that the induced reserve capacity-choice game
has a unique interior Nash equilibrium. We then return to the full network
formation game and show that every strict Nash equilibrium has a complete
core-periphery structure. We provide sufficient conditions for the
existence of a strict Nash equilibrium for every positive linking cost $\kappa$. Finally,
we focus on weighted-star equilibria, which provide a tractable class
for the comparative statics and policy analysis that follow.

\medskip{}

\subsubsection*{Existence of a Nash Equilibrium on a Fixed Network}

We first fix the access network and characterize reserve capacity choices.

\begin{prop}
\noindent \label{Existence-FixNet}{If $\psi<\frac{\gamma}{\lambda(n-1)}$
and $0<\beta<\lambda$, then there exists a unique and interior Nash
equilibrium $\mathbf{z}$ for any given network $\mathbf{g}$.}
\end{prop}

The result reflects the substitutability between own reserves and reserve capacity accessible through the network. Greater access reduces an organization's incentive to hold reserves itself, but the bound on $\psi$ limits this substitution effect sufficiently that every
organization continues to hold positive reserve capacity. 
Since $\beta<\gamma$, even an organization with no access to others' reserves holds less than $\zeta$ in reserve and therefore less than its endowment. Hence the unique equilibrium is
interior. The Appendix uses the contraction mapping theorem to establish existence and uniqueness, derives interiority from the equilibrium reserve bounds, and verifies that the auxiliary and original fixed-network games have the same reserve-capacity best responses. 

\subsubsection*{Core-Periphery Network and Equilibrium Characterization}

Below, we define complete core-periphery networks, which are central to
the equilibrium characterization that follows. Related core-periphery
structures have been documented in empirical studies of hospital
patient-transfer and emergency-response networks
\citep{lomipallotti2012,ku2024}. Recall that we obtain the undirected
network $\overline{\mathbf{g}}$ from $\mathbf{g}$ by taking
$\overline{g}_{i,j}=\max\{g_{i,j},g_{j,i}\}=\overline{g}_{j,i}$.

\begin{defn}
\label{CPG}A core-periphery network $\overline{\mathbf{g}}$
is such that there exists a partition of $N$ into two sets, $P(\overline{\mathbf{g}})$
(the periphery) and $C(\overline{\mathbf{g}})$ (the core), such that
$\overline{g}_{i,j}=0\ \forall i,j\in P(\overline{\mathbf{g}})$ and
$\overline{g}_{i,j}>0$ $\forall i\neq j\in C(\overline{\mathbf{g}})$.
A complete core-periphery network is a core-periphery network such
that $\overline{g}_{i,j}>0$ $\forall i,j:\ i\in P(\overline{\mathbf{g}})$,
$j\in C(\overline{\mathbf{g}})$.
\end{defn}

A core-periphery network is complete if every peripheral organization is connected to every core organization. Note that the complete network is a complete core-periphery network,
since we can partition $N$ into $C(\overline{\mathbf{g}})=N$ and
$P(\overline{\mathbf{g}})=\emptyset$.

\begin{prop}\label{CCP EQ}

In any strict Nash equilibrium $\mathbf{s}=(\mathbf{z},\mathbf{g})$,
$\mathbf{\overline{g}}$ admits a complete core-periphery partition such
that $z_{i}=z_{j}$ $\forall i,j\in P(\overline{\mathbf{g}})$ and
$z_{i}>z_{j}$ $\forall i,j:\ i\in C(\overline{\mathbf{g}})$, $j\in P(\overline{\mathbf{g}})$.
Moreover, $g_{i,j}=0$ $\forall i,j:\ i\in C(\overline{\mathbf{g}}),\ j\in P(\overline{\mathbf{g}})$.
\end{prop}

Proposition \ref{CCP EQ} shows that every strict Nash equilibrium
admits a complete core-periphery partition in which peripheral
organizations hold identical reserves and, whenever both groups
are nonempty, core organizations hold strictly greater reserves.
For this partition, no core organization extends a link to the
periphery. Empty and complete networks are included by taking
the core and the periphery, respectively, to be empty.

The argument begins with the observation that organizations holding
greater reserves provide more accessible reserve capacity per unit of
relationship cost. In a strict equilibrium, whenever an organization
links to another organization, its links to all other organizations with
weakly greater reserves must have weight one. Otherwise, reallocating
link weights could preserve accessible reserve capacity without increasing
costs. In particular, each organization extends at most one link
with weight strictly between zero and one.

To see how these properties generate a core-periphery structure,
suppose that the associated undirected graph is not complete. The
organizations holding minimum reserves can then be taken as the
periphery, which must contain at least two organizations: if there were
only one minimum-reserve organization, it would link to every
higher-reserve organization, and the equilibrium linking properties
would also connect the higher-reserve organizations to one another,
making the associated undirected graph complete. There can be
no links among them, since a link between two minimum-reserve
organizations, together with the linking properties above, would make
the associated graph complete. Since every peripheral organization
holds strictly fewer reserves than every organization outside the
periphery, it must link to every higher-reserve organization. Hence
every peripheral organization is connected to every core organization.
Moreover, if a peripheral organization links to a higher-reserve
organization, every other organization must also link to that
organization: otherwise an organization with a weaker link could
profitably increase its link and reoptimize its own reserves. Thus the
higher-reserve organizations are connected to one another as well,
yielding a complete core-periphery partition.

Finally, a link from the core to the periphery would imply sufficiently
extensive outgoing access that, because access to others' reserves
substitutes for own reserves, it is incompatible with the higher reserve
holdings that characterize core organizations. Hence no core organization
links to the periphery under this partition. If the associated graph is
complete, the all-core partition applies. The Appendix provides the
formal proof.

\medskip{}

Example 1 presents two different equilibrium networks.

\begin{figure}[H]
\centering
\singlespacing
\captionsetup{skip=3pt}
\captionsetup[subfigure]{skip=1pt}

\newcommand{\networkpanel}[2]{%
  \includegraphics[trim=0bp 69bp 0bp 0bp,clip,height=#2]{#1}\par
  \nointerlineskip
  \includegraphics[viewport=34 4 225 66,clip,width=4cm]{#1}%
}

\caption{\label{fig:eq} Equilibrium Networks and Emergency Reserves.}
\begin{subfigure}[t]{0.45\linewidth}
  \centering
  \networkpanel{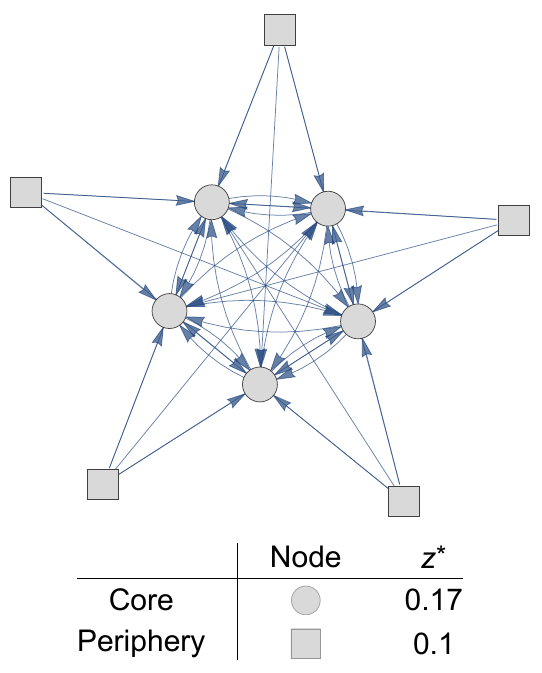}{3.539cm}
  \caption{}
\end{subfigure}\hspace{0.04\linewidth}%
\begin{subfigure}[t]{0.45\linewidth}
  \centering
  \networkpanel{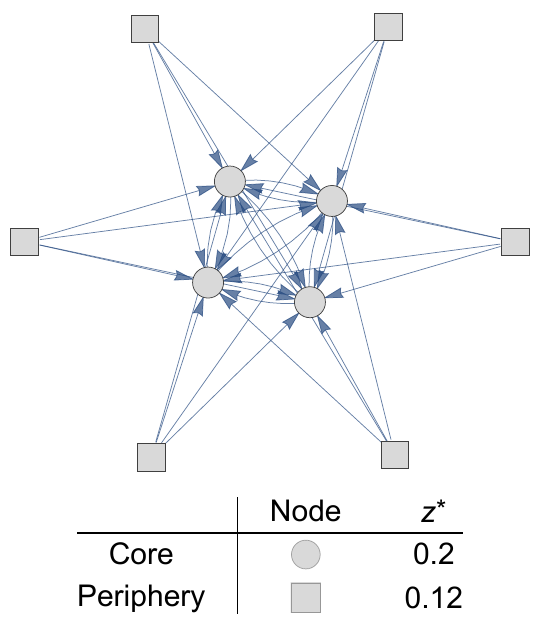}{3.468cm}
  \caption{}
\end{subfigure}
\floatfoot{\footnotesize\textit{}Reserve capacities are rounded to the second decimal. Panel (a) presents an equilibrium network with $5$ agents in the core. Panel (b) presents an equilibrium network with $4$ agents in the core. In both panels, all links are binary, i.e. $g_{i,j}\in\{0,1\},\forall i,j \in N$.}
\end{figure}

\medskip{}

\textbf{Example 1:} \textit{Assume $n=10$, $\gamma=12$, $\lambda=9$, $\beta=1$, $\psi=0.5$, $\kappa=3$, $\emerbound=5$.
The following are two equilibrium networks: the complete core-periphery
graph with 5 agents in the core and binary links only, as depicted
in Panel (a) of Figure \ref{fig:eq}, and the complete core-periphery graph
with $4$ agents in the core and binary links only, as depicted
in Panel (b) of Figure \ref{fig:eq}. Holding parameters fixed, the sparser equilibrium with four core organizations has higher aggregate reserves and higher reserves per organization in both the core and the periphery.}

\subsubsection*{Existence of a Strict Equilibrium in the Network Formation Game}

In Proposition \ref{Existence-SNE-1} we provide a sufficient condition such that
for any linking cost $\kappa$, the network formation game has a strict Nash equilibrium.

Define
\[
\bar{\beta}\equiv
\frac{\gamma\lambda^{2}\psi(\gamma+\lambda\psi)}
{2\gamma^{2}(\gamma-\lambda)+\gamma\lambda^{2}\psi+\lambda^{3}\psi^{2}}.
\]
Since $\gamma>\lambda>0$, we have $\bar{\beta}>0$.

\begin{prop}
\label{Existence-SNE-1}If $\beta<\bar{\beta},$ then for
any linking cost $\kappa>0$, there exists a strict Nash equilibrium
$\mathbf{s}=(\mathbf{\mathbf{z}},\mathbf{g})$. Moreover, if $\beta>0$, then $\mathbf{z>0}$.\footnote{If $\beta\leq0$, then a strict Nash equilibrium trivially exists for every $\kappa>0$ since each agent optimally chooses $z_i=0$. Therefore, the unique equilibrium network for every $\kappa$ is the empty network.}
\end{prop}

Proposition \ref{Existence-SNE-1} ensures that a strict equilibrium
exists for every positive relationship cost. At high
relationship costs $\kappa$ the empty network is a strict Nash equilibrium. As relationships
become less costly, weighted-star and denser complete core-periphery
configurations can be sustained. The condition
$\beta<\bar{\beta}$ guarantees that the parameter regions supporting
these different configurations overlap, so that no positive value of
$\kappa$ is left without a strict equilibrium. These regions may overlap and Proposition \ref{Existence-SNE-1}  does therefore not imply uniqueness.

Recall that $\beta=\gamma-n\rx$. Thus, the condition is satisfied when
the return to the active resource, $r^x$, is sufficiently close to
$\gamma/n$, the marginal expected benefit of reserves at zero own and
accessible reserve capacity. In this sense, when the incentive to hold reserves
in isolation is not too strong, adjustments in network structure are
sufficient to sustain a strict equilibrium across all positive
relationship costs. This existence result provides the background for
the next subsection, where we focus on weighted-star networks to
obtain sharper equilibrium and comparative-statics results.

\subsubsection*{The Weighted Star }

We first provide a formal definition of a star and a weighted star.
Recall that we obtain the undirected network $\overline{\mathbf{g}}$
from $\mathbf{g}$ by taking $\overline{g}_{i,j}=\max\{g_{i,j},g_{j,i}\}=\overline{g}_{j,i}$.

\begin{defn}\label{StarNet}
A network $\mathbf{g}$ is a star if its associated undirected
network $\overline{\mathbf{g}}$ admits a complete core-periphery
partition $(C,P)$ with $|C|=1$ and $g_{i,j}>0$ for every
$i\in P$ and $j\in C$.
A weighted star is a star network $\mathbf{g}$ such that
$g_{i,j}\in(0,1)$ for at least one pair of distinct
organizations $i,j\in N$.
\end{defn}

We refer to the sole core organization as the center and denote
the set of weighted-star networks by $\mathbf{g}^{s}$. This
configuration concentrates access on a single organization and
allows network adjustment to be studied continuously through one link weight.
Recall that $0<\beta<\lambda$ is equivalent to
$\gamma/n>\rx>c/n$. An organization without access to others'
reserves holds $z_C=\zeta\beta/\gamma$. Define $\kappa_0\equiv v'(0)\psi z_C$ and $\kappa_1\equiv v'(\psi z_C)\psi z_C$, with $\kappa_1<\kappa_0$. These thresholds measure the marginal
benefit of increasing a link to such an organization at weights
zero and one, respectively. Proposition \ref{unique s}
characterizes weighted-star equilibria and gives a sufficient
condition for uniqueness among strict equilibria, providing
the basis for the comparative statics and policy analysis below.

\begin{restatable}{prop}{PropositionStarNetwork}\label{unique s}
Suppose $\gamma/n>\rx>c/n$. A strict Nash equilibrium
$\mathbf{s}=(\mathbf{z},\mathbf{g})$ with
$\mathbf{g}\in\mathbf{g}^{s}$ exists if and only if
$\kappa\in(\kappa_1,\kappa_0)$.
When this condition holds, every such equilibrium has the
following properties:
\begin{itemize}
\item[(i)]
Every peripheral organization extends a link of the same weight
$g_s\in(0,1)$ to the center. The center extends no links.

\item[(ii)]
The common link weight satisfies $\kappa=v'\left(\psi g_s z_C\right)\psi z_C$ and $z_C=\frac{\zeta(\gamma-n\rx)}{\gamma}$, where $z_C$ is the reserve capacity of the center.
Holding all other primitives fixed, $g_s$ is differentiable
with respect to $\gamma$ and $\rx$ in the open
parameter region in which a strict weighted-star equilibrium
exists.

\item[(iii)]
If, in addition, $\rx>\gamma/(2n)$, then $\mathbf{s}$ is the
unique strict Nash equilibrium of the network formation game,
up to relabeling of organizations.
\end{itemize}
\end{restatable}

The weighted star reflects the substitution between own reserves
and accessible reserve capacity. The center has no outgoing access
and therefore holds $z_C$, whereas peripheral organizations reduce
their own reserves in response to access to the center. The center
thus provides more accessible reserve capacity per unit of relationship
cost than any peripheral organization. Peripheral organizations
prefer to concentrate their access on the center, while their
lower reserves make links to them unattractive to the center
under the proposition's assumptions.

All peripheral organizations face the same trade-off. After
optimally adjusting own reserves, the marginal benefit of
strengthening a link decreases with its weight. A cost between
$\kappa_1$ and $\kappa_0$ therefore makes some access worthwhile
but full access excessive, yielding a common interior weight.
The smooth, strictly decreasing marginal benefit also makes this
weight vary continuously in $\rx$ and $\gamma$ within the
weighted-star region.

When $\rx>\gamma/(2n)$, the marginal benefit of a link at full weight
is at most $\kappa_1$. Since $\kappa>\kappa_1$, an organization would
gain by reducing the weight of any such link. In a strict equilibrium, each organization can therefore extend at
most one positive link (Lemma~\ref{OneWeightedLink}). If it does,
the organization receiving the link must hold more reserves than any
other organization to which it could link (Lemma~\ref{Upward Linking}). Choose an organization $h$ with the highest reserves. If two other
organizations were linked, the organization receiving the link would
have to hold strictly more reserves than $h$. The network therefore
cannot be complete. By
Proposition~\ref{CCP EQ}, each peripheral organization must link to
every core organization, leaving a weighted star as the only nonempty
possibility. Since $\kappa<\kappa_0$, forming a link is profitable in
the empty network. In the star, the marginal benefit of access to the
center falls with link weight and equals $\kappa$ at a unique common
weight $g_s$. The strict Nash equilibrium is therefore unique up to
the identity of the center.

\subsection{Comparative Statics}

In this section, we analyze how changes in the return on the
active resource $\rx$ and the penalty for unmet demand $\gamma$
affect equilibrium reserve capacity. We first focus on
weighted-star equilibria. Our first result shows that, locally
within the weighted-star region, a decrease in $\rx$ can,
counterintuitively, lead peripheral organizations to reduce
their reserves when $\rx$ is sufficiently high. An increase
in $\gamma$ also reduces peripheral reserves throughout this
region. We explain these responses through changes in accessible
reserve capacity and compare them with a benchmark in which
link weights are fixed. The reversal with respect to $\rx$
depends on link adjustment, whereas the reduction in reserves
following an increase in $\gamma$ can also occur with fixed
link weights.

We express equilibrium outcomes in terms of $\rx$ and $\gamma$,
holding all other primitive parameters fixed and suppressing
them from the notation.

\medskip{}

\textbf{Equilibrium Network and Reserve Capacity:}
Recall that $\beta\equiv\gamma-n\rx$ and
$\lambda\equiv\gamma-c$. For given $\rx$ and $\gamma$,
let $\mathbf{g}(\rx,\gamma)$ denote the network of a selected
strict Nash equilibrium, and write organization $i$'s
corresponding reserve capacity as
$z_i(\rx,\gamma,\mathbf{g}(\rx,\gamma))$.
Keeping the network as a separate argument allows us to
distinguish parameter changes with the network fixed from
changes that also involve network adjustment.

We first study weighted-star equilibria and then compare
binary complete core-periphery equilibria with multiple
organizations in the core.

\medskip{}

\textbf{Weighted Star Network:}
For the weighted-star comparisons, select a strict weighted-star
equilibrium, fix the identity of the center, and vary parameters
within an open region in which this equilibrium exists.
Denote the common weight of peripheral organizations' links
to the center by $g_s(\rx,\gamma)$. By Proposition
\ref{unique s}, this weight is differentiable with respect
to $\rx$ and $\gamma$ within this region, and the center's
reserve capacity is
\begin{align*}
z_C(\rx,\gamma)
\equiv \frac{\zeta(\gamma-n\rx)}{\gamma}.
\end{align*}
Using the best response \eqref{BRF}, each of the $n-1$
peripheral organizations holds
\begin{align*}
z_P(\rx,\gamma,g_s(\rx,\gamma))
\equiv
\frac{\zeta(\gamma-n\rx)}{\gamma}
\left(
1-\frac{\gamma-c}{\gamma}\psi g_s(\rx,\gamma)
\right).
\end{align*}
We retain the link weight as a separate argument to facilitate
the comparison with fixed link weights below.

Proposition \ref{CS_Star} presents the comparative statics for
weighted-star equilibria. The center's reserve capacity is
strictly decreasing in the return on the active resource $\rx$
and strictly increasing in the penalty for unmet demand $\gamma$.
For peripheral organizations, reserve capacity is strictly
increasing in $\rx$ when the return exceeds the threshold
identified in the proposition, and strictly decreasing in $\gamma$.

\begin{restatable}{prop}{ComparativeStaticsGammaRx}\label{CS_Star}
Let $\rx$ and $\gamma$ be such that the equilibrium network $\mathbf{g}(\rx,\gamma)$ is a weighted star network with corresponding link $g_s(\rx, \gamma)$. Then:
\begin{itemize}
\item[(i)] $\partial z_C(\rx,\gamma)/\partial\rx\le0$ and $\partial z_C(\rx,\gamma)/\partial\gamma\ge0$, i.e. the reserve capacity of the center is decreasing in $\rx$ and increasing in $\gamma$.
\item[(ii)] There exists
$\overline{\rx}=\frac1n[\gamma-\sqrt{\gamma\kappa/(\zeta^2\psi)}]
\in(c/n,\gamma/n)$ such that, wherever a weighted-star equilibrium
exists,
$\partial z_P(\rx,\gamma,g_s(\rx,\gamma))/\partial\rx\ge0$
if and only if $\rx\ge\overline{\rx}$, i.e. peripheral
organizations' reserve capacity is nondecreasing in $\rx$ when
$\rx\ge\overline{\rx}$.\footnote{The threshold
$\overline{\rx}$ need not itself lie in a weighted-star interval.
The derivative comparison applies only where a weighted-star
equilibrium exists.}
\item [(iii)] $\partial z_P(\rx,\gamma,g_s(\rx, \gamma))/\partial\gamma\le0$, i.e. peripheral organizations' reserve capacity is decreasing in $\gamma$.
\end{itemize}
\end{restatable}

We briefly comment on Proposition \ref{CS_Star}. The reserve-capacity
best response can be written as
\[
z_i(y_i)
=\zeta\left(1-\frac{n\rx}{\gamma}\right)
-\frac{\lambda}{\gamma}y_i.
\]
Thus, holding accessible reserve capacity fixed, a higher return to the
active resource reduces reserve capacity. For the center, $y_C=0$, so
this directly implies that its reserve capacity decreases with $\rx$.
For a peripheral organization, the effect is less immediate. A higher
$\rx$ reduces the center's reserve capacity and hence, for a given link
weight, reduces the capacity accessible from the center. Because own
and accessible capacity are substitutes, this offsets the direct
incentive to reduce reserves. With a fixed link weight, however, the
direct effect dominates and peripheral reserve capacity still decreases
with $\rx$.

Endogenous link formation introduces an additional adjustment margin.
Wherever a strict weighted-star equilibrium exists, peripheral reserve
capacity is nondecreasing in $\rx$ if and only if
$\rx\ge\overline{\rx}$. Since it would decrease with $\rx$ at a fixed
link weight, this reversal requires the equilibrium link weight to fall
sufficiently, reducing accessible capacity and inducing peripheral
organizations to hold more of their own reserves.

The comparative static with respect to $\gamma$ is different. A higher
penalty for unmet emergency needs increases the center's reserve
capacity but reduces peripheral organizations' own reserve capacity.
The latter effect is not specific to endogenous network formation: as
shown in the Appendix, peripheral reserve capacity can also decrease
with $\gamma$ when the link weight is fixed. What matters for shortage
exposure is instead the resulting change in total available capacity.

Let
\[
y_P(\rx,\gamma,g_s(\rx,\gamma))
=\psi g_s(\rx,\gamma)z_C(\rx,\gamma)
\]
denote the accessible reserve capacity of a peripheral organization, and let
$y_C(\rx,\gamma)=0$. The next proposition shows that an increase in
$\gamma$ raises $z_i+y_i$ for every organization, despite the reduction
in peripheral organizations' own reserve capacity. Conversely, an
increase in $\rx$ reduces total available reserve capacity. Thus, a
higher penalty for unmet emergency needs, or a lower return to the
active resource, reduces organizations' exposure to shortages.

\begin{restatable}{prop}{ComparativeStaticsTotalResourcesGammaRx}
\label{Prop: CS_Star_ProbRunningOut}
Let $\gamma$ and $\rx$ be such that the equilibrium network
$\mathbf{g}(\rx,\gamma)$ is a weighted star network with corresponding
link weight $g_s(\rx,\gamma)$. Then total available reserve capacity
$z_i+y_i$ is strictly increasing in $\gamma$ and strictly decreasing
in $\rx$ for every $i\in N$.
\end{restatable}

Proposition \ref{Prop: CS_Star_ProbRunningOut} distinguishes own
reserve capacity from the capacity available through the network. When
$\gamma$ increases, peripheral organizations reduce their own reserve
capacity, but their total available reserve capacity $z_P+y_P$
increases. Accessible capacity therefore rises by more than own reserve
capacity falls, reducing their exposure to shortages.

The comparative static with respect to $\rx$ illustrates a different
margin. For sufficiently large $\rx$, peripheral organizations can
increase their own reserve capacity even though their total available
reserve capacity falls. In this case, the reduction in accessible
capacity more than offsets the increase in own reserves: the center
becomes a weaker source of reserve capacity, and peripheral
organizations substitute toward their own reserves while becoming more
exposed to shortages.

\begin{cor}\label{cor:aggregate-vulnerability}
Let
\[
Z=z_C+(n-1)z_P
\]
denote aggregate reserve capacity. At any parameter value
supporting a strict weighted-star equilibrium,
\[
\frac{\partial Z}{\partial\rx}\ge0
\quad\Longleftrightarrow\quad
\rx\ge r_Z^x,
\]
where
\[
r_Z^x\equiv
\frac{\gamma}{n}
\left[
1-
\sqrt{
\frac{(n-1)\kappa}
{\zeta^2\psi[\gamma(n-1)+c]}
}
\right].
\]
At the same time,
$\partial(z_i+y_i)/\partial\rx<0$ for every $i\in N$.
Hence, whenever $\rx>r_Z^x$ and a strict weighted-star equilibrium
exists, aggregate reserve capacity increases with $\rx$ even
though every organization's total available reserve capacity falls.
\end{cor}

Corollary \ref{cor:aggregate-vulnerability} shows that every agent
can become more exposed to shortages in equilibrium, even as
aggregate reserves increase. When $\rx>r_Z^x$ and a strict
weighted-star equilibrium exists, a marginal increase in $\rx$
reduces the center's own reserves, while peripheral agents lose
more in accessible capacity than they gain in own reserves.
The combined increase in peripheral reserves nevertheless exceeds
the center's reduction, raising $Z$. Thus, the endogenous adjustment
of reserve holdings and access relationships can leave every agent
more exposed to a shock, despite an increase in aggregate reserves: what
matters is not only how much reserve capacity is held, but also
where it is held and who can access it.

\subsubsection*{Multiple Agents in the Core}

We next examine how the forces identified in the weighted-star
case extend to equilibria with multiple core organizations.
We focus on strict binary complete core-periphery equilibria
 with at least one core organization and at least one peripheral organization. The main analysis
examines changes in the return to the active resource, $\rx$.\footnote{The
Appendix also reports reserve capacity responses to $\gamma$ while
holding a binary configuration fixed.}

For a given $\rx$, several such strict Nash equilibria may exist and
differ in the number of core organizations. Let $\mathbf g(\rx,m)$
denote a binary complete core-periphery network with $m$ core
organizations, and define the set of core sizes sustained in strict
Nash equilibrium by
\[
N_c(\rx)
=
\left\{
m\in\{1,\ldots,n-1\}:
\text{there exists a strict Nash equilibrium with network }
\mathbf g(\rx,m)
\right\}.
\]
The set $N_c(\rx)$ may be empty. By construction, it excludes the empty
network, the complete network, and weighted configurations. Since strict
Nash equilibria need not be unique, the comparative static in $\rx$
compares the sets of sustainable core sizes. When both sets being
compared are nonempty, we order them using the strong set order defined
below.

\begin{defn}
Let $S$ and $S'$ be nonempty subsets of $\mathbb{N}$. We say that
$S'$ dominates $S$ in the strong set order if, for every
$s'\in S'$ and $s\in S$, $\max\{s',s\}\in S' \text{ and }
\min\{s',s\}\in S$.
\end{defn}

Intuitively, $S'$ lies weakly above $S$: values belonging only to
$S'$ exceed every value in $S$, while values belonging only to $S$
lie below every value in $S'$. The sets may overlap, so this does
not require every element of $S'$ to exceed every element of $S$.

Proposition \ref{prop:CS_NC} characterizes reserve holdings and network structure when the core contains multiple organizations. As $\rx$ increases while the equilibrium network remains unchanged, all organizations reduce their reserves. When two equilibrium networks with different core sizes coexist at a given $\rx$, reserve holdings are higher in the sparser network in both the core and the periphery. Finally, for sufficiently large $\rx$, the equilibrium network becomes sparser as $\rx$ increases.

\begin{prop}\label{prop:CS_NC}
For the binary configurations defining $N_c$, let
$c/n<\tilde r^x\le\rx<\gamma/n$. Then:
\begin{enumerate}[label=(\roman*)]
\item If $\mathbf{g}$ is an equilibrium network under $\rx$ and
$\tilde{r}^x$, then
$z_i(\rx,\mathbf{g})\leq z_i(\tilde{r}^x,\mathbf{g})$
for all $i\in N$.
\item If $n_c,\tilde{n}_c\in N_c(\rx)$ with
$n_c<\tilde{n}_c$, then
$z_i(\rx,\mathbf{g}(\rx,n_c))
\geq z_i(\rx,\mathbf{g}(\rx,\tilde{n}_c))$
for every organization $i$ that belongs to the core in both networks
or to the periphery in both networks.
\item[(iii)] If $\tilde r^x>(\gamma+c)/(2n)$ and both
$N_c(\tilde r^x)$ and $N_c(\rx)$ are nonempty, then
$N_c(\tilde r^x)$ dominates $N_c(\rx)$ in the strong set order.
\end{enumerate}
\end{prop}

Proposition \ref{prop:CS_NC} is presented in three parts. Part (i) considers increases in $\rx$ for which the
equilibrium network, including its weights, remains unchanged.
All organizations then reduce their reserve capacity. Part (ii)
holds $\rx$ fixed and compares different equilibrium networks.
Organizations remaining in the same role hold more reserve capacity
in the equilibrium with fewer core organizations. Although each
core organization holds more reserves, the smaller number of core
organizations implies less accessible reserve capacity for organizations
retaining their roles, inducing them to hold more reserves themselves.
Finally, part (iii) shows that, for sufficiently large $\rx$, the
set of sustainable core sizes shifts weakly downward in the strong
set order as $\rx$ increases, provided both sets are nonempty.
If the equilibrium moves to a smaller core, the associated reduction
in accessible reserve capacity for organizations retaining their roles
works against the direct incentive to reduce their own reserves.

\section{Optimal Subsidy of Reserve Capacity}

In this section, we study the problem of a public authority that can provide a uniform per-unit subsidy to
organizations' capacity reserves. The authority's objective
incorporates the opportunity cost of allocating resources to
reserves rather than to ordinary activity, the expected cost of unmet emergency
needs, and the fiscal cost of
the subsidy.\footnote{FEMA's SAFER
program, for example, evaluates funding applications according to their
effects on daily operations, financial need, and benefits to
fire departments and their communities, and reviews proposed
costs and feasibility \citep[pp.~22, 25]{fema2025safer}.
These criteria motivate attention to service outcomes and
public expenditure.}
To keep the policy analysis tractable, we focus on weighted-star
equilibria. This
allows us to study adjustment through link intensity while
abstracting from changes in core size that
can arise when equilibria have multiple core organizations.

\textbf{Subsidy for Reserve Capacity:} The authority chooses a per-unit amount of subsidy $s\ge0$ to agents' reserve capacities. In this case, the expected utility for each $i$ is given by:

\begin{equation}
\hat u_{i}(z_{i},\mathbf{g}_{i};s)=r^{x}(w_{i}-z_{i})+sz_i-\frac{1}{n}\widehat\Pi_{i}(z_{i},y_i)-\tilde{\kappa}\sum_{j\in N}g_{i,j}.
\end{equation}

A subsidy $s$ reduces the opportunity cost of reserves to
$\rx-s$. For $0\le s<\rx$, Lemma
\ref{app:subsidy-equivalence} establishes that the original
subsidized game and the auxiliary game with payoff
$u_i+n\zeta sz_i$ have identical joint best responses,
Nash equilibria, and strict Nash equilibria.

With links fixed, this equivalence requires additional
conditions. To cover the fixed-network benchmark,
we use the reserve best response derived from the original
payoff. For $0\le s<\rx$, it is
\begin{equation}\label{eq:subsidy-br}
z_i(y_i;s)=
\max\left\{
0,\,
\zeta\left(1-\frac{n(\rx-s)}{c}\right),\,
\frac{\zeta[\gamma-n(\rx-s)]-(\gamma-c)y_i}{\gamma}
\right\}.
\end{equation}
At $s=\rx$, every reserve level in $[\zeta,w_i]$ is privately
optimal, and we select $z_i=\zeta$, the minimum optimal reserve
level and the authority's preferred choice. For $s>\rx$, each
organization uniquely chooses $z_i=w_i$. The selection at
$s=\rx$ does not affect the optimal subsidy, since Lemma
\ref{app:high-subsidy-dominance} establishes that every equilibrium
at $s\ge\rx$ is dominated by zero subsidy.

Denote by $z_i(s,\mathbf{g}(s))$ and $y_i(s,\mathbf{g}(s))$, respectively, the equilibrium reserves and accessible reserve capacity for agent $i$ as a function of the subsidy $s$ and the equilibrium network $\mathbf{g}(s)$ given $s$.
\pagebreak{}

\textbf{The Public Authority's Optimization Problem:}
For notational convenience, write $z_i(s)\equiv z_i(s,\mathbf g(s))$ and $y_i(s)\equiv y_i(s,\mathbf g(s))$. Both quantities incorporate the response of the equilibrium
network to the subsidy. The authority chooses $s\ge0$ to maximize
\begin{equation}\label{eq:planner-objective}
W(s)=\sum_{i=1}^n\left[
\rx(w_i-z_i(s))-s z_i(s)
-\frac{\gamma}{2n\zeta}
\bigl(\zeta-z_i(s)-y_i(s)\bigr)_+^2
\right].
\end{equation} 
The authority weighs the benefits of ordinary activity and
reductions in expected unmet emergency needs against the
fiscal cost of the subsidy. We interpret $\rx(w_i-z_i)$ as the value of
services delivered through ordinary activity and the shortage
term as the expected loss from unmet emergency needs.
We assume that the authority shares the organizations'
valuations of these outcomes, $\rx$ and $\gamma$.
Subsidy expenditure reduces the funds available
for other uses, to which the authority assigns unit marginal
value.

Relationship and
access costs are borne by the organizations and receive
no direct weight in the public authority's objective. They nevertheless affect the authority's payoff through
organizations' reserve capacity and linking decisions and the resulting
expected level of unmet emergency needs.
Their exclusion reflects the assumption that the authority
evaluates service outcomes and expenditure from its own
budget, without separately valuing organizations' operating
surplus or subsidy receipts. Accordingly, $W(s)$ represents
the funding authority's objective rather than aggregate
social welfare.\footnote{Including both relationship and expected access costs
can change the optimal subsidy, even with fixed links, because
reserve capacity holdings and expected transfers respond to the subsidy.
With endogenous links, the modified objective need not remain
concave under the maintained assumptions.}

\subsection{Analysis}
Lemma \ref{app:high-subsidy-dominance} shows that every equilibrium
at a subsidy $s\ge\rx$ yields a lower value of the authority's
objective than every equilibrium at zero subsidy. We can therefore
restrict the characterization of an optimal subsidy to $0\le s<\rx$.

\textbf{Linking Cost:} We maintain $c<n\rx<\gamma$.
For each $s$, let $\kappa_0(s)$ and $\kappa_1(s)$ denote
the formal threshold expressions obtained by replacing $\rx$
with $\rx-s$ in the algebraic expressions for $\kappa_0$ and
$\kappa_1$, respectively. Their explicit formulas are given
in the Appendix. We impose the linking-cost conditions
\begin{align}\label{cond}
\kappa>\kappa_1(s) \text{ for all } s\ge0
\quad\text{and}\quad
\kappa>\kappa_0(s) \text{ for all } s\ge\rx-c/n.
\end{align}

For $0\le s<\rx$, we restrict attention to strict Nash equilibria.
Under \eqref{cond}, Lemma \ref{app:policy-envelope} shows that
the weighted star is the unique strict equilibrium up to
relabeling when $\kappa<\kappa_0(s)$; otherwise, the empty
configuration is the unique pure Nash equilibrium and is strict.

If $\kappa<\max_{s\ge0}\kappa_0(s)$, let
$\underline s<\overline s$ denote the two real solutions
to $\kappa_0(s)=\kappa$. Under \eqref{cond}, these thresholds
satisfy $0<\overline s<\rx-c/n$, while $\underline s$ may be
negative. Within $0\le s<\rx$, the selected network is a
weighted star precisely for
$s\in(\underline s,\overline s)\cap[0,\infty)$ and is empty
otherwise, including at threshold equality.
If instead $\kappa\ge\max_{s\ge0}\kappa_0(s)$, the selected
network is empty throughout $0\le s<\rx$.

To complete the equilibrium specification outside the range
relevant for optimal policy, consider $s\ge\rx$.
At $s=\rx$, each organization is indifferent among reserve
capacity levels in $[\zeta,w_i]$; we select the minimum optimal
reserve level, $z_i=\zeta$, for every $i$.
For $s>\rx$, each organization uniquely chooses $z_i=w_i$.
In both cases, the equilibrium network is empty.
Thus, the selected equilibrium network $\mathbf{g}(s)$ is
either a weighted star or the empty network for every $s\ge0$.

The selected equilibrium link weight, defined to be zero when
the network is empty, is continuous in the subsidy $s$, but
may have a kink at thresholds where the selected network
switches between a weighted star and the empty network.

\subsection{The Optimal Subsidy}
In this subsection, we characterize the planner's optimal subsidy for reserve capacity. We focus on environments in which the resulting equilibrium network is either a weighted star or the empty network. We first establish existence of the optimal subsidy and provide conditions under which it is unique. We then compare the optimal subsidy to the benchmark in which the network is fixed, and derive conditions under which the optimal subsidy is higher or lower in the endogenous case. Finally, we present comparative statics and show that the optimal subsidy is decreasing in the penalty for unmet emergency needs, $\gamma$.

\begin{restatable}{prop}{MaxProblemUniqueSol}\label{prop:subsidy-existence}
There exists $s^*\ge0$ such that $s^*\in \arg \max_{s\ge0} W(s)$. Moreover, if $\kappa<\kappa_0(0)$ and $\rx>\gamma/2n$, then $s^*$ is unique.
\end{restatable}
To build intuition for Proposition \ref{prop:subsidy-existence},
recall the equilibrium characterization in
Lemma \ref{app:policy-envelope}. Equilibrium reserve levels
and link weights vary continuously within each network
configuration and converge to the empty-network values at
each transition. Hence $W(s)$ is continuous for $0\le s<\rx$.
The proof shows that $W(s)$ is strictly decreasing on subsidy
intervals where the selected network is empty and $s<\rx$.
Separately, Lemma \ref{app:high-subsidy-dominance} shows that
every subsidy $s\ge\rx$ yields a lower objective value than
zero subsidy. Thus, if $\kappa\ge\max_{s\ge0}\kappa_0(s)$, the equilibrium
network is empty at every subsidy and the optimal subsidy
is $s^*=0$. Otherwise, the equilibrium network is empty for
$\overline{s}\le s<\rx$. Since $W(s)$ is strictly decreasing
on this interval, $W(s)<W(\overline{s})$ for every
$s\in(\overline{s},\rx)$. Together with the exclusion of $s\ge\rx$,
this reduces the problem to maximizing the continuous
objective on the compact interval $[0,\overline{s}]$,
establishing existence.

For uniqueness, the condition $\rx>\gamma/(2n)$ ensures strict
concavity of $W(s)$ on the weighted-star interval. The additional
condition $\kappa<\kappa_0(0)$ ensures that the equilibrium network
is a weighted star throughout $[0,\overline{s})$. Continuity at
$\overline{s}$ then extends strict concavity to $[0,\overline{s}]$,
yielding a unique optimal subsidy.

The Appendix shows that a small reduction in the subsidy from
$\overline{s}$ raises the authority's payoff, so zero is the only
possible boundary optimum. By strict concavity, the optimum is
interior precisely when the marginal return to a subsidy at zero
is positive, taking into account how organizations adjust their
reserves and access relationships. We maintain the two conditions
for uniqueness throughout the remainder of this section.

Next, we compare the optimal subsidy when organizations
choose the weights of their links to the center with the
optimal subsidy when those weights are fixed at some
$g\in[0,1]$. This comparison highlights how network
formation affects the optimal policy.

Write the authority's objective as $W(s,g_s(s))$ to make
its dependence on the equilibrium link weight explicit.
The optimal subsidy is
$s^*=\arg\max_{s\ge0}W(s,g_s(s))$.
For a fixed network, define
$s_F(g)=\arg\max_{s\ge0}W(s,g)$.
Using the exact reserve responses, the Appendix shows that
the fixed-network objective is strictly concave until
peripheral organizations have enough own and accessible
reserves to meet every possible shock. For higher subsidies
below $\rx$, the objective is strictly decreasing. Subsidies $s\ge\rx$ are
again excluded by Lemma \ref{app:high-subsidy-dominance}.
The Appendix therefore establishes that $s_F(g)$ exists
and is unique for every $g\in[0,1]$.

\begin{restatable}{prop}{SubsidyEndovsFixed}
\label{prop:subsidy-comparison}
Under the maintained assumptions, suppose that
$\kappa<\kappa_0(0)$ and $\rx>\gamma/(2n)$.
For every $g\in[0,1]$:
\begin{enumerate}
\item[(i)]
If $s_F(g)\ge\overline s$, then $s^*\le s_F(g)$.
The same conclusion holds if $0\le s_F(g)<\overline s$,
$g_s'(s_F(g))\le0$, and $g_s(s_F(g))\le g$,
where $g_s'(0)$ denotes the right derivative.

\item[(ii)]
If $0<s_F(g)<\overline s$, $g_s'(s_F(g))\ge0$,
and $g_s(s_F(g))\ge g$, then $s^*\ge s_F(g)$.
\end{enumerate}
\end{restatable}

For $s_F(g)<\overline s$, part (i) reflects two mechanisms.
First, at a given subsidy, stronger links allow peripheral
organizations to hold less reserve capacity themselves
while increasing their total available reserve capacity,
$z_P+y_P$. This reduces
the combined opportunity and fiscal costs of reserves and
expected unmet emergency needs, so $W_g>0$. If a marginal
increase in the subsidy weakly reduces equilibrium link
weights at $s_F(g)$, this adjustment weakly lowers the
authority's marginal return to the subsidy.

Second, stronger links increase the marginal return to a
subsidy, as captured by $W_{sg}>0$. Hence, if
$g_s(s_F(g))\le g$, the marginal return evaluated at the
endogenous link weight is weakly lower than at the fixed
benchmark weight. Together, these effects imply
$s^*\le s_F(g)$. For $0<s_F(g)<\overline s$, the reverse
conditions yield $s^*\ge s_F(g)$, as in part (ii).

A natural short-run benchmark fixes assistance arrangements at their
zero-subsidy weights, $g=g_s(0)$. Organizations then start with the
same reserves and access relationships under either specification.
As the subsidy changes, they adjust their reserves in both cases.
Allowing them also to revise their access relationships can raise or
lower the optimal subsidy.\footnote{Let $n=3$, $\gamma=\zeta=\psi=1$, $c=0.1$, and
$\kappa=0.2052$. For each value of $\rx$, the fixed-network benchmark
holds link weights at their zero-subsidy level $g_s(0)$. At $\rx=0.18$,
the optimal subsidy is approximately $0.00094$ when link weights adjust
and $0.02035$ when they are fixed. Raising $\rx$ to $0.20$ reverses
the ranking. The optimal subsidy is then approximately $0.01984$ when
link weights adjust and $0.00885$ when they are fixed. Both examples
satisfy \eqref{cond}, and the case $\rx=0.18$ also satisfies the
sufficient condition below for link weights to decrease as the subsidy
rises.}

The Appendix also provides a simpler sufficient condition
for part (i). Define
\[
\bar\kappa=
\frac{\zeta^2(\gamma-c)\psi(\gamma-n\rx)}{2\gamma}
<\kappa_0(0).
\]
If both $\kappa<\bar\kappa$ and \eqref{cond} hold,
$g_s$ is strictly decreasing on $[0,\overline s]$.
Consequently, $g_s(0)\le g$ is sufficient for
$s^*\le s_F(g)$.

Our final result on the optimal subsidy establishes its
comparative statics with respect to the penalty for unmet
emergency needs, $\gamma$. To make this dependence explicit,
we write the authority's objective as $W(s,\gamma)$ and
denote the corresponding optimal subsidy by
$s^*(\gamma)=\arg\max_{s\ge0}W(s,\gamma)$.
The next proposition shows that, under its stated assumptions,
$s^*(\gamma)$ is locally weakly decreasing in $\gamma$
whenever $0<s^*(\gamma)<\overline{s}$, so that the optimum
is interior and the equilibrium network is a weighted star.

\begin{restatable}{prop}{OptimalSCSGamma}\label{prop:subsidy-gamma}
Suppose that $\kappa<\kappa_0(0)$ and $\rx>\gamma/2n$. If $s^*(\gamma)\in(0,
\overline{s})$, then
$\frac{\partial s^*(\gamma)}{\partial\gamma} \le 0$.
\end{restatable}

By Proposition~\ref{prop:subsidy-existence}, the authority can restrict
attention to $[0,\overline{s}]$. Its payoff falls as the subsidy rises
on the empty-network interval $[\overline{s},\rx)$, and zero subsidy
dominates every $s\ge\rx$. Since $\kappa<\kappa_0(0)$, the equilibrium
is a weighted star throughout $[0,\overline{s})$. At an interior optimum,
$W_s(s^*(\gamma),\gamma)=0$: the benefit of a further reduction in
expected unmet demand just covers the cost in forgone ordinary activity
and additional subsidy payments. Now suppose that $\gamma$ rises while
the subsidy stays at its original level. A shortage becomes more costly,
but organizations also have a stronger incentive to protect themselves.
The center holds more reserves, and peripheral organizations gain more
capacity through access to the center than they give up in own reserves.
Fewer shocks therefore exhaust the reserves available to each
organization. Moreover, a given increase in the subsidy now induces
the center to add fewer reserves. Accounting for these responses,
the Appendix shows that the marginal payoff from raising the subsidy
falls at the original optimum, $W_{s\gamma}<0$. Since
$\rx>\gamma/(2n)$ ensures $W_{ss}<0$ by \eqref{app:curvature},
the authority restores the first-order condition by lowering the
subsidy. The optimal subsidy thus falls locally as $\gamma$ rises.

\section{Conclusion}

Joint choices of reserve capacity and access relationships
determine both where reserves are held and who can use them.
Organizations with greater capacity attract links, while access
to others' reserves reduces incentives to hold reserves themselves,
producing complete core-periphery structures in strict Nash
equilibria. Within weighted-star equilibria, a marginal increase
in the return to ordinary activity can raise aggregate reserves
even as every organization becomes more exposed to unmet emergency
needs. For a public authority weighing ordinary activity, expected
unmet emergency needs, and subsidy expenditure, network adjustment
also changes the return to subsidizing reserves. The weighted-star
policy analysis identifies sufficient conditions for a weakly lower
or higher optimal subsidy than under fixed links, depending on the
response and relative level of equilibrium link weights. The effects
of reserve subsidies thus depend on how organizations adjust access
to others' reserves as well as their own holdings.

\newpage

\bibliographystyle{apalike}
\bibliography{ref}
\newpage
\appendix
\section*{Appendix}

\subsection*{Exact payoffs and the auxiliary game}
Maintain the uniform specialization $\epsilon\sim\mathcal U[0,\zeta]$,
$0<\zeta\le\min_iw_i$, $r^x>0$, $\gamma>c>0$,
$0<\psi\le1$, and $\tilde\kappa>0$, with
\[
\beta=\gamma-nr^x,\qquad \lambda=\gamma-c,\qquad
\kappa=n\zeta\tilde\kappa.
\]
Write $(a)_+=\max\{a,0\}$. The stated three cases of realized loss
are equivalently $c(\epsilon-z_i)_++\lambda(\epsilon-z_i-y_i)_+$.
For $a \geq 0$, evaluating the integrals under the uniform distribution gives 
\[
E[(\epsilon-a)_+]=\frac1\zeta\int_0^\zeta(\epsilon-a)_+\,d\epsilon
=\frac{(\zeta-a)_+^2}{2\zeta}.
\]
Hence, the conditional expected loss and the original payoff are exactly
\begin{align}
\widehat\Pi_i(z_i,y_i)&=
\frac{c(\zeta-z_i)_+^2+\lambda(\zeta-z_i-y_i)_+^2}{2\zeta},
\label{app:exact-loss}\\
\hat u_i&=r^x(w_i-z_i)-\frac{\widehat\Pi_i(z_i,y_i)}n
-\tilde\kappa\sum_jg_{i,j}.
\label{app:exact-payoff}
\end{align}
The factor $1/n$ is the probability that $i$ is the single organization
hit. Let $\widehat\Gamma$ be this original game and $\Gamma$ the
auxiliary game with payoff \eqref{LQUtility} on the same entire
strategy space. Define the choice-independent constant
$C_i=n\zeta r^xw_i-\gamma\zeta^2/2$ and
$U_i=n\zeta\hat u_i-C_i$. Expanding the squares, using
$(\zeta-a)_+^2=(\zeta-a)^2-(a-\zeta)_+^2$, gives the global identity
\begin{equation}\label{app:global-identity}
U_i=u_i+\frac c2(z_i-\zeta)_+^2
+\frac\lambda2(z_i+y_i-\zeta)_+^2.
\end{equation}
Thus $U_i\ge u_i$ everywhere, with equality exactly when
$z_i+y_i\le\zeta$. Because the shock distribution has support only on $[0,\zeta]$, the quadratic expression derived for $z_i+y_i\leq\zeta$ does not in general equal the original expected payoff when $z_i+y_i>\zeta$. Beyond that region, we use the same quadratic expression only as an auxiliary extension.
\begin{lem}\label{PayoffDevEndoNet}
Under the maintained assumptions above, the original game
$\widehat{\Gamma}$ and auxiliary game $\Gamma$ have identical joint
best-response sets over reserve capacity and links for every profile
of opponents' strategies. Every best response satisfies
$z_i+y_i<\zeta$. Consequently, the two games have the same Nash
equilibria and strict Nash equilibria.
\end{lem}

\begin{proof}
Fix $i$ and the opponents' strategies. All deviations below respect
$0\le z_i\le w_i$, $0\le g_{i,j}\le1$, and $g_{i,i}=0$.
If $z_i>\zeta$, replace its strategy by $z_i'=\zeta$ and
$\mathbf{g}_i'=\mathbf{0}$. The loss from the shock remains zero,
ordinary-use return rises strictly, and relationship cost weakly falls.
The deviation is feasible since $w_i\ge\zeta$.

If instead $z_i\le\zeta$ and $z_i+y_i>\zeta$, keep $z_i$ fixed
and multiply every outgoing weight by
$a=(\zeta-z_i)/y_i\in[0,1)$. Then $y_i'=\zeta-z_i$.
In \eqref{app:exact-loss}, the first square is unchanged and the
second is zero before and after the deviation. Relationship cost
falls strictly, since $y_i>0$ implies $\sum_j g_{i,j}>0$ and
$\tilde{\kappa}>0$.

It follows that every maximizer of the original payoff belongs to
\[
D_i=\{(z_i,\mathbf{g}_i)\in S_i:z_i+y_i\le\zeta\}.
\]
Since $U_i$ is a positive affine transformation of the original payoff,
it has the same maximizers. Continuity and compactness ensure that
$U_i$ attains a maximum $M_i$, and every maximizer lies in $D_i$,
where $u_i=U_i$. Since $u_i\le U_i\le M_i$ everywhere by
\eqref{app:global-identity}, it follows that the maximum of $u_i$
is also $M_i$. Moreover, $u_i=M_i$ implies $U_i=M_i$, while every
maximizer of $U_i$ also maximizes $u_i$. Thus the two games have
identical best-response sets, including at the zero-reserve boundary.

It remains to rule out $z_i+y_i=\zeta$. Any positive link to an
organization with zero reserves can be removed while strictly reducing
relationship costs. At a remaining strategy with
$z_i+y_i=\zeta$ and $y_i>0$, multiply all outgoing weights by $1-t$.
For sufficiently small $t>0$, the change in $U_i$ is
\[
t\kappa\sum_j g_{i,j}-\frac{\lambda}{2}t^2y_i^2>0.
\]
If $y_i=0$, after removing any links to organizations with zero
reserves, equality requires $z_i=\zeta$. Reducing reserves by a
sufficiently small $h>0$ increases $U_i$ by
\[
n\zeta r^x h-\frac{\gamma}{2}h^2>0.
\]
Hence every best response in either game satisfies
$z_i+y_i<\zeta$.

Identical best-response sets imply identical Nash equilibria.
A pure-strategy Nash equilibrium is strict precisely when each
player's strategy is its unique best response to the opponents'
strategies. Hence strict Nash equilibria are also preserved.
\end{proof}

For arbitrary accessible capacity $y_i$, maximizing the auxiliary
payoff over own reserve capacity gives
\begin{align}
z_i(y_i)&=\max\left\{0,\frac{\zeta\beta-\lambda y_i}{\gamma}\right\},
\label{app:constrained-br}\\
v(y)&=\zeta\lambda y-\frac{\lambda}{2}y^2+
\frac{(\zeta\beta-\lambda y)_+^2}{2\gamma},
\label{app:constrained-value}
\end{align}
where $v(y)$ is the optimized auxiliary payoff before relationship
costs. The upper bound $w_i$ does not bind, since $r^x>0$ implies
$\max\{\zeta\beta/\gamma,0\}<\zeta\le w_i$. The function $v$ is
continuously differentiable and strictly concave. We use \eqref{app:constrained-value}  to evaluate deviations in access relationships in the auxiliary game. Lemma \ref{PayoffDevEndoNet} implies that the same best responses apply in the original game.

\subsection*{Fixed networks: Lemma \ref{PayoffDevFixNet} and Proposition 1}
\begin{lem}\label{PayoffDevFixNet}
For any fixed network, if $nr^x\ge c$ (equivalently
$\beta\le\lambda$), the original and auxiliary reserve games
have identical best responses for every profile of opponents' reserves,
and identical Nash equilibria and strict Nash equilibria.
If $\beta\le0$, their unique equilibrium is $\mathbf z=\mathbf0$.
If $0<nr^x<c$, the two reserve responses to a given $y_i$ coincide
if and only if $y_i\le\zeta nr^x/c$.
\end{lem}

\begin{proof}
For fixed $y_i$, the derivative of the normalized exact payoff is
\[
\frac{\partial U_i}{\partial z_i}
=-n\zeta r^x+c(\zeta-z_i)_++\lambda(\zeta-z_i-y_i)_+.
\]
It is strictly decreasing on $[0,\zeta]$ and strictly negative
for $z_i\ge\zeta$. On $[0,\zeta]$ it is the maximum of the two
decreasing expressions
$c(\zeta-z_i)-n\zeta r^x$ and
$\gamma(\zeta-z_i)-\lambda y_i-n\zeta r^x$.
The larger of their two roots, truncated at zero, therefore gives
the unique exact reserve-capacity best response
\begin{equation}\label{app:exact-br}
\max\left\{0,\ \zeta\left(1-\frac{nr^x}{c}\right),\
\frac{\zeta\beta-\lambda y_i}{\gamma}\right\}.
\end{equation}
Each term in the maximum is strictly below $\zeta$, so
$w_i\ge\zeta$ is nonbinding. If $nr^x\ge c$, then
$\zeta(1-nr^x/c)\le0$, and \eqref{app:exact-br} coincides with
the auxiliary best response \eqref{app:constrained-br} for every
$y_i\ge0$, including $y_i>\zeta$. The original and auxiliary
reserve games therefore have identical best-response sets. If
$\beta\le0$, both reserve-capacity best-response functions are
identically zero, so the unique equilibrium is
$\mathbf z=\mathbf0$.

If $0<nr^x<c$, then $\zeta(1-nr^x/c)>0$. Moreover,
\[
\frac{\zeta\beta-\lambda y_i}{\gamma}
-\zeta\left(1-\frac{nr^x}{c}\right)
=\frac{\lambda}{\gamma}
\left(\frac{\zeta nr^x}{c}-y_i\right).
\]
Hence the original and auxiliary reserve best responses coincide
if and only if
\[
y_i\le\frac{\zeta nr^x}{c}.
\]
For larger $y_i$, the original best response is
$\zeta(1-nr^x/c)>0$, while the auxiliary best response is smaller.
\end{proof}
\begin{proof}[Proof of Proposition 1]
Let $\alpha=\zeta\beta/\gamma$ and
$\omega=\lambda\psi/\gamma$. The simultaneous constrained
best-response map is
\[
T_i(\mathbf z)=\max\left\{0,\alpha-\omega\sum_j g_{i,j}z_j\right\}.
\]
For any $\mathbf z\in[0,\alpha]^n$, we have
$0\le T_i(\mathbf z)\le\alpha$, so $T$ maps
$[0,\alpha]^n$ into itself. Moreover, using
\[
|\max\{0,a\}-\max\{0,b\}|\le |a-b|,
\]
we obtain
\[
|T_i(\mathbf z)-T_i(\mathbf z')|
\le
\omega\sum_j g_{i,j}|z_j-z_j'|
\le
\omega(n-1)\|\mathbf z-\mathbf z'\|_\infty,
\]
where the last inequality uses $g_{i,i}=0$ and
$0\le g_{i,j}\le1$. Taking the maximum over $i$ gives
\[
\|T(\mathbf z)-T(\mathbf z')\|_\infty
\le
\omega(n-1)\|\mathbf z-\mathbf z'\|_\infty.
\]
Since $\omega=\lambda\psi/\gamma$, the assumption
$\psi<\gamma/[\lambda(n-1)]$ implies $\omega(n-1)<1$.
Thus $T$ is a contraction on $[0,\alpha]^n$, and the contraction
theorem gives a unique fixed point.

Every equilibrium lies in $[0,\alpha]^n$. At the fixed point,
\[
z_i
\ge
\alpha-\omega\sum_j g_{i,j}\alpha
\ge
\alpha[1-\omega(n-1)]>0,
\qquad
z_i\le\alpha<\zeta\le w_i.
\]
Thus the unique constrained equilibrium is interior and solves
\begin{equation}\label{eq: Linear System}
\left[I+\frac{\lambda\psi}{\gamma}G\right]\mathbf z
=\frac{\zeta\beta}{\gamma}\mathbf1.
\end{equation}
By Lemma \ref{PayoffDevFixNet}, the original game has the same unique
equilibrium. 
\end{proof}

\subsection*{Core-periphery structure: Proposition 2}
All lemmas in this subsection are stated for strict Nash equilibria of the auxiliary game with strictly positive relationship costs. By Lemma \ref{PayoffDevEndoNet}, these results also hold in the original game. In equilibrium, no organization links to an organization that holds no reserves,
since deleting that link saves cost without changing accessible reserve capacity.
\begin{lem}\label{OneWeightedLink}
An agent extends at most one link with weight in $(0,1)$.
If such a link is directed to $k$, every full-weight link is directed
to an agent with reserves strictly greater than $z_k$.
\end{lem}

\begin{proof}
Suppose two weights are interior, to $l$ and $k$, with $z_k\ge z_l>0$.
Reduce $g_{i,l}$ by $\nu>0$ and increase $g_{i,k}$ by
$\nu z_l/z_k$, for $\nu$ sufficiently small. Accessible
reserve capacity changes by $-\psi\nu z_l+\psi\nu(z_l/z_k)z_k=0$,
whereas cost weakly decreases. This contradicts the assumption that the strategy profile is a strict Nash equilibrium.
The identical transfer from a full link to an interior link proves
the second assertion if the organization receiving the full link has
weakly smaller reserves.
\end{proof}

\begin{lem}\label{Upward Linking}
If $g_{i,l}>0$, then $g_{i,k}=1$ for every
$k\in N\setminus\{i,l\}$ with $z_k\ge z_l$.
\end{lem}
\begin{proof}
If $g_{i,k}<1$, decrease $g_{i,l}$ by $\nu>0$ and increase
$g_{i,k}$ by $\nu z_l/z_k$, for $\nu$ sufficiently small, exactly
as in the preceding proof. This leaves all reserves unchanged and
preserves $i$'s total accessible reserve capacity $y_i$, while weakly
reducing relationship cost, contradicting strictness. 
\end{proof}

\begin{lem}\label{Lower_Links_Always}
If $z_i<z_l$, then $g_{i,l}>0$.
\end{lem}
\begin{proof}
Equation \eqref{app:constrained-br} implies $y_i>y_l$, even if $z_i=0$.
Suppose $g_{i,l}=0$. If also $g_{l,i}=0$, both agents face the same
optimization over links to third agents and can imitate each other's
optimized strategies. The reserve bounds do not prevent this imitation, since every optimal
reserve choice lies below $\zeta\le w_i,w_l$. Strictness and $z_i\ne z_l$ make
this impossible.
Thus $g_{l,i}>0$, implying $z_i>0$. By Lemma \ref{Upward Linking},
$l$ fully links to every third agent with reserves greater than $z_i$.
The same lemma and $g_{i,l}=0$ imply that $i$ links only to agents
with reserves strictly greater than $z_l$. Consequently
\[
y_l\ge\psi g_{l,i}z_i+
\psi\sum_{\substack{j\ne l\\z_j>z_i}}z_j
>
\psi\sum_{z_j>z_l}z_j\ge y_i,
\]
contradicting $y_i>y_l$.
\end{proof}

\pagebreak{}
\begin{lem}\label{Equal Outcoming Links-1}
If $g_{i,l}>0$ and $z_i\le z_l$, then
$g_{k,l}\ge g_{i,l}$ for every $k\ne l$.
\end{lem}

\begin{proof}
Suppose $g_{k,l}<g_{i,l}$, and set
$\Delta=\psi(g_{i,l}-g_{k,l})z_l>0$.
Since $g_{k,l}<1$, agent $k$ has no link to any other organization
with reserves weakly below $z_l$. Agent $i$ fully links to every
organization with reserves strictly above $z_l$, and $i$ itself is not such an organization.
It follows, taking account of the exclusion of self-links, that
$y_k+\Delta\le y_i$.
Strict optimality for $i$ gives
\[
v(y_i)-v(y_i-\Delta)>\kappa(g_{i,l}-g_{k,l}).
\]
Concavity of the globally constrained value \eqref{app:constrained-value}
then implies
\[
v(y_k+\Delta)-v(y_k)
\ge v(y_i)-v(y_i-\Delta)
>\kappa(g_{i,l}-g_{k,l}).
\]
Agent $k$ can profitably raise its weight to $g_{i,l}$ and reoptimize
its reserves, a contradiction.
\end{proof}

\begin{lem}\label{app:positivity}
If $\beta>0$, all reserve capacities in a strict equilibrium are positive.
If $\beta\le0$, the unique equilibrium is the empty network with zero reserves.
\end{lem}
\begin{proof}
The second assertion follows from \eqref{app:constrained-br} and
strictly positive relationship costs. For the first, some agent must hold positive reserves, since at the
profile with zero reserves and no links any agent can profitably increase
its reserve capacity: the marginal payoff from reserves at zero is
$\zeta\beta>0$.
Suppose $z_i=0$. By the preceding two lemmas, for every positive-reserve
organization $j$, $g_{i,j}>0$ and $g_{k,j}\ge g_{i,j}$ for $k\ne j$.
For a positive-reserve agent $k$,
$y_k\ge y_i-\psi g_{i,k}z_k$. Set
$\alpha=\zeta\beta/\gamma$ and $b=\lambda/\gamma$.
Since $\alpha-by_i\le0$,
\[
z_k=\alpha-by_k
\le \alpha-by_i+b\psi g_{i,k}z_k
\le b\psi z_k<z_k,
\]
a contradiction.
\end{proof}

\begin{proof}[Proof of Proposition 2]
For $\beta\le0$ take an empty core. Otherwise, all reserves
are positive by Lemma \ref{app:positivity}. If the associated
undirected graph is complete, take $C=N$ and $P=\emptyset$.
Henceforth suppose that it is not complete, and let
$\underline Z$ be the set of organizations with minimum reserves. If one organization in
$\underline Z$ links to another organization in $\underline Z$, cutoff
linking implies that it links to every other agent.
Each of these organizations then receives a link from every remaining agent
by Lemma \ref{Equal Outcoming Links-1}. This would make the associated undirected graph complete,
contrary to our supposition. Hence there are no links within
$\underline Z$. Take $P=\underline Z$ and $C=N\setminus P$. Every peripheral agent links to
every core agent by Lemma \ref{Lower_Links_Always}, and every core
agent receives links from all other agents by
Lemma \ref{Equal Outcoming Links-1}. Thus, the associated undirected graph has a complete core-periphery
structure. All peripheral organizations hold the same reserve capacity,
and every core organization holds strictly more.
It remains to verify the direction of core-periphery links.

Since every core organization receives a link from every other
organization, $|P|=1$ would make the associated undirected graph
complete. Thus $|P|\ge2$. If a core organization extends an
interior-weight link to a peripheral organization, Lemma
\ref{Upward Linking} implies that it fully links to every other
peripheral organization, since peripheral reserves are equal.
Consequently, any core-to-periphery link entails a full
core-to-periphery link. It therefore suffices to exclude the latter.

If $i\in C$ fully links to $j\in P$, cutoff linking makes all of
$i$'s outgoing weights one. Since both organizations hold positive
reserves, their reserve best-response conditions are
\[
\gamma z_i
=\zeta\beta-\lambda\psi\left(
z_j+\sum_{k\ne i,j}z_k\right)
\]
and
\[
\gamma z_j
=\zeta\beta-\lambda\psi\left(
g_{j,i}z_i+\sum_{k\ne i,j}g_{j,k}z_k\right).
\]
Subtracting and rearranging gives
\[
(\gamma-\lambda\psi)(z_i-z_j)
=
\lambda\psi\left[
(g_{j,i}-1)z_i+
\sum_{k\ne i,j}(g_{j,k}-1)z_k
\right]
\le
\lambda\psi\sum_{k\ne i,j}(g_{j,k}-1)z_k
\le0.
\]
Since $\gamma>\lambda\psi$, this contradicts $z_i>z_j$.
\end{proof}

\subsection*{Strict existence: Proposition 3}
Throughout this subsection first take
$0<\beta<\lambda$.
The empty network has $z_i=\zeta\beta/\gamma$ and is a strict
equilibrium if and only if
\begin{equation}\label{app:k0}
\kappa\ge\kappa_0
=\frac{\zeta^2\beta\lambda\psi(\gamma-\beta)}{\gamma^2}.
\end{equation}
Equality is included because, at $\kappa=\kappa_0$, the marginal gain
from adding a link at zero is zero, but strict concavity of $v$ implies
that every strictly positive link deviation yields a strictly lower payoff.

\pagebreak{}
\begin{lem}\label{kappaStar}
A strict weighted-star equilibrium exists if and only if
$\kappa_1<\kappa<\kappa_0$, where
\begin{equation}\label{app:k1}
\kappa_1=
\frac{\zeta^2\beta\lambda\psi
[\gamma(\gamma-\beta)-\psi c\beta]}{\gamma^3}.
\end{equation}
Its center holds $z_C=\zeta\beta/\gamma$, all peripheral weights
equal $g_s\in(0,1)$, and $\kappa=v'(\psi g_sz_C)\psi z_C$.
\end{lem}
\begin{proof}
By Proposition \ref{CCP EQ}, the center has no outgoing links. Each peripheral agent's joint choice of its own reserves and the weight
of its single link to the center reduces to the same strictly concave
problem
\[
\max_{g\in[0,1]}\{v(\psi g z_C)-\kappa g\}.
\]
Hence they choose the same weight, and an interior solution satisfies
$\kappa=v'(\psi g_s z_C)\psi z_C$. Its marginal benefit decreases
strictly from $\kappa_0$ at weight zero to $\kappa_1$ at weight one.
At the candidate solution,
$z_P=z_C(1-\lambda\psi g_s/\gamma)>0$.
A peripheral agent's unused link to another peripheral agent has
strictly lower marginal benefit than its link to the center.
For the center,
\[
\kappa-v'(0)\psi z_P
=\frac{\zeta^2g_s\beta\lambda(\lambda-\beta)\psi^2}{\gamma^2}>0.
\]
Thus it strictly prefers not to link. Strict concavity of \eqref{app:constrained-value} makes these
first-order link conditions sufficient. Moreover, since
$z_C>z_P$, a peripheral agent obtains any given amount of accessible
capacity at strictly lower relationship cost from the center than from
another peripheral agent; together with the strict no-link condition
for the center and the unique reserve best response, this gives a
unique best response for every agent.
\end{proof}

We next characterize strict equilibria with binary complete
core-periphery networks. These results are used in the proof of
Proposition \ref{Existence-SNE-1} and in the multiple-core comparison
in Proposition \ref{prop:CS_NC}.
\begin{lem}\label{app:binary-ccp}
Suppose $0<\beta<\lambda$ and let $m\in\{1,\ldots,n-1\}$.
Consider a binary complete core-periphery configuration with $m$
core organizations, in which every organization links with weight one
to every core organization other than itself and all other links have
weight zero. The reserve and accessible-capacity levels are
\begin{align}
z_C(m)&=\frac{\zeta\beta}
{\gamma+(m-1)\lambda\psi},&
z_P(m)&=z_C(m)\left(1-\frac{\lambda\psi}{\gamma}\right),
\label{app:binary-reserves}\\
y_C(m)&=\psi(m-1)z_C(m),&
y_P(m)&=\psi m z_C(m).
\nonumber
\end{align}
Both reserve levels are positive and total available reserve capacities are
below $\zeta$.

The configuration is a strict Nash equilibrium precisely when
\[
\underline\kappa(m)\le\kappa\le\bar\kappa(m),
\]
where
\begin{align}
\underline\kappa(m)
&\equiv v'(y_C(m))\psi z_P(m)
\notag\\
&=
\frac{\zeta^2\beta\lambda\psi(\gamma-\lambda\psi)
[\gamma-\beta+(m-1)(\lambda-\beta)\psi]}
{\gamma[\gamma+(m-1)\lambda\psi]^2},
\label{app:lower}\\
\bar\kappa(m)
&\equiv v'(y_P(m))\psi z_C(m)
\notag\\
&=
\frac{\zeta^2\beta\lambda\psi
[\gamma(\gamma+(m-1)\lambda\psi)
-\beta(\gamma+\gamma m\psi-\lambda\psi)]}
{\gamma[\gamma+(m-1)\lambda\psi]^2}.
\label{app:upper}
\end{align}
The supporting interval has positive width:
\begin{equation}\label{app:width}
\bar\kappa(m)-\underline\kappa(m)
=
\frac{\zeta^2\beta\lambda\psi^2(\lambda-\beta)}
{\gamma[\gamma+(m-1)\lambda\psi]}
>0.
\end{equation}
Both endpoints decrease with $m$.
\end{lem}

\begin{proof}
At any strict equilibrium, Lemma \ref{app:positivity} implies
that all organizations hold positive reserves. Since every core organization fully links to every other core
organization, subtracting the reserve capacity best-response conditions of
any two core organizations gives
$(\gamma-\lambda\psi)(z_i-z_j)=0$. Hence all core organizations
hold the same reserves, $z_C$. All peripheral organizations access
the same core reserves and therefore also hold the same reserve capacities,
$z_P$. Their reserve capacity best-response conditions are
\[
\gamma z_C
=\zeta\beta-\lambda\psi(m-1)z_C,
\qquad
\gamma z_P
=\zeta\beta-\lambda\psi m z_C.
\]
Solving gives \eqref{app:binary-reserves} and the stated expressions
for $y_C$ and $y_P$. Under the maintained parameter assumptions, both reserve levels
are positive, and $z_C+y_C<\zeta$ and $z_P+y_P<\zeta$.

For fixed opponents' reserves, after maximizing over own reserves the
marginal payoff from increasing $g_{i,j}$ is
\[
v'(y_i)\psi z_j-\kappa.
\]
Thus an absent link requires
$v'(y_i)\psi z_j\le\kappa$, whereas a link at weight one requires
$v'(y_i)\psi z_j\ge\kappa$. All absent links point to peripheral
organizations and all full links point to core organizations. Since
$y_P>y_C$ and $v'$ is decreasing, the tightest absent-link condition is the core-periphery condition
\[
\kappa\ge v'(y_C)\psi z_P=\underline\kappa(m),
\]
while the tightest full-link condition is the periphery-to-core condition
\[
\kappa\le v'(y_P)\psi z_C=\bar\kappa(m).
\]
Substitution of \eqref{app:binary-reserves} into
\eqref{app:constrained-value} gives the closed-form expressions
\eqref{app:lower} and \eqref{app:upper}. If either bound is violated,
a sufficiently small increase in an absent core-to-periphery link or
decrease in a full periphery-to-core link is profitable. Hence the
bounds are necessary.

Now suppose
$\underline\kappa(m)\le\kappa\le\bar\kappa(m)$. For fixed opponents' reserve capacities, maximizing over own reserves
gives the reduced payoff
\[
v(y_i)-\kappa\sum_{j\ne i}g_{i,j}.
\]
This payoff is jointly concave in outgoing link weights because $v$
is concave and $y_i$ is linear in those weights. At the candidate
vector, the marginal payoff from increasing a link weight is
nonpositive for absent links and nonnegative for full links.
Since absent links can only be increased and full links can only
be reduced, concavity implies that no feasible change in outgoing
link weights can increase the payoff. Since $v$ already incorporates
the optimal reserve choice, this also rules out any profitable
joint change in reserves and links.

It remains to show that each organization's best response is unique. Consider first a deviation to
$\mathbf g_i'$ that changes accessible capacity from $y_i$ to
$y_i'\ne y_i$. Strict concavity of $v$ and the boundary first-order
conditions imply
\[
v(y_i')-v(y_i)
-\kappa\sum_{j\ne i}(g_{i,j}'-g_{i,j})
<
v'(y_i)(y_i'-y_i)
-\kappa\sum_{j\ne i}(g_{i,j}'-g_{i,j})
\le0.
\]
Hence every such deviation is strictly worse, including when
a relevant marginal-payoff inequality holds with equality.

If instead a nonzero change in link weights preserves $y_i$, it
must reduce weights on links to core organizations and increase
weights on links to peripheral organizations, since the former
are all at one and the latter at zero. Since $z_C>z_P$, preserving
$y_i$ requires the total increase in peripheral-link weights to
exceed the total reduction in core-link weights. Total relationship
cost therefore rises strictly, while $v(y_i)$ is unchanged. Finally, with the link vector
unchanged, \eqref{app:constrained-br} gives a unique optimal reserve
choice, so any distinct reserve choice is strictly worse. Thus each organization has a unique best response, so the Nash equilibrium
is strict, including when $\kappa=\underline\kappa(m)$ or
$\kappa=\bar\kappa(m)$.

Subtracting \eqref{app:lower} from \eqref{app:upper} gives
\eqref{app:width}. Moreover, $z_C$ and $z_P$ decrease with $m$, while
$y_C$ and $y_P$ increase with $m$. Since total available capacity is
below $\zeta$, $v'$ is positive at $y_C$ and $y_P$, and strict
concavity makes $v'$ decreasing. The representations
$\underline\kappa(m)=v'(y_C)\psi z_P$ and
$\bar\kappa(m)=v'(y_P)\psi z_C$ therefore imply that both endpoints
decrease with $m$.
\end{proof}
\begin{proof}[Proof of Proposition 3]
For $\beta\le0$, Lemma \ref{app:positivity} proves the result for every
$\kappa>0$. For $\beta>0$, the stated bound $\beta<\bar\beta$ implies
$\beta<\lambda$. Substituting the definition of $\bar\beta$ and
factoring gives
\[
\lambda-\bar\beta=
\frac{\lambda(\gamma-\lambda)(\gamma-\lambda\psi)
(2\gamma+\lambda\psi)}
{2\gamma^2(\gamma-\lambda)+\gamma\lambda^2\psi
+\lambda^3\psi^2}>0,
\]
where the inequality follows from $\gamma>\lambda>0$ and
$0<\psi\le1$, which make every factor in the numerator and
every term in the denominator strictly positive.

Empty and weighted-star equilibria cover $[\kappa_0,\infty)$ and
$(\kappa_1,\kappa_0)$, respectively. Binary configurations cover
the remaining costs, as follows.

For integers $m\ge2$, define
\[
B(m)=
\frac{\lambda^2\psi(m-1)
[\gamma+(m-2)\lambda\psi][\gamma+(m-1)\lambda\psi]}
{B_1(m)},
\]
where
\begin{align*}
B_1(m)={}&2\gamma^3+\gamma^2\lambda[3(m-2)\psi-2]\\
&+\lambda^3\psi^2[2m-3+(m-2)(m-1)^2\psi]\\
&+\gamma\lambda^2\psi[5-2m+(m-2)(2m-3)\psi].
\end{align*}
To establish $B_1(m)>0$, write $t=m-2\ge0$. Then
\begin{align*}
B_1(m)={}&2\gamma^2(\gamma-\lambda)
+\gamma\lambda^2\psi+\lambda^3\psi^2\\
&+t\gamma\lambda\psi(3\gamma-2\lambda)
+\gamma\lambda^2\psi^2t(2t+1)\\
&+\lambda^3\psi^2[2t+t(t+1)^2\psi]>0.
\end{align*}
All terms are nonnegative, and the first is strictly positive.

For $2\le m\le n-1$, Lemma \ref{app:binary-ccp} shows that both
endpoints decrease with $m$. Hence the intervals supporting
configurations with $m-1$ and $m$ core organizations overlap
if and only if
$\underline\kappa(m-1)\le\bar\kappa(m)$.
Using \eqref{app:lower} and \eqref{app:upper} gives
\[
\bar\kappa(m)-\underline\kappa(m-1)
=
\frac{\zeta^2\beta\lambda\psi^2
B_1(m)[B(m)-\beta]}
{\gamma[\gamma+(m-2)\lambda\psi]^2
[\gamma+(m-1)\lambda\psi]^2}.
\]
Since all factors outside $B(m)-\beta$ are strictly positive,
the overlap condition is equivalent to $\beta\le B(m)$.
The same identity holds at $m=n$ when $\bar\kappa(n)$ denotes
the formal expression \eqref{app:upper} evaluated at $n$.

Moreover, putting $B(m)$ and $B(2)$ over a common denominator
and factoring the numerator gives
\[
B(m)-B(2)=
\frac{\lambda^2\psi(\gamma-\lambda\psi)(\gamma-\lambda)(m-2)
\mathcal P(m)}
{B_1(2)B_1(m)}\ge0,
\]
where
\[
\mathcal P(m)=2\gamma^3+\gamma^2\lambda\psi(4m-3)
+\gamma\lambda^2\psi^2(2m^2-2m-1)
+\lambda^3\psi^3(m-1)^2>0.
\]
The sign follows from $m\ge2$, $\gamma>\lambda>0$, and
$0<\psi\le1$; in particular, $2m^2-2m-1\ge3$.
Since $B(2)=\bar\beta$, the assumed bound
$\beta<\bar\beta$ guarantees all adjacent overlaps, as well as
$\bar\kappa(n)>\underline\kappa(n-1)$.
Because $\bar\kappa(1)=\kappa_1$, the binary intervals for
$1\le m<n$ therefore cover
$[\underline\kappa(n-1),\kappa_1]$.

For the complete binary network, all reserves equal $z_C(n)$,
and each organization accesses
$y_C(n)=\psi(n-1)z_C(n)$. Define
\[
\kappa^c
\equiv v'(y_C(n))\psi z_C(n)
=
\frac{\zeta^2\beta\lambda\psi
[\gamma-\beta+(n-1)(\lambda-\beta)\psi]}
{[\gamma+(n-1)\lambda\psi]^2}.
\]
Every outgoing link has weight one and marginal payoff
$\kappa^c-\kappa$. Thus, for $0<\kappa\le\kappa^c$, concavity
of the reduced payoff rules out profitable link deviations.
Any nonzero feasible change in link weights strictly reduces
accessible capacity, since every outgoing link has weight one
at the candidate configuration and all other organizations
hold positive reserves. Strict concavity
of $v$, together with the unique reserve best response, therefore
makes this equilibrium strict, including at $\kappa=\kappa^c$.

The formal expression \eqref{app:upper} evaluated at $n$ satisfies
\[
\kappa^c-\bar\kappa(n)
=\frac{(\zeta\beta\psi)^2\lambda c}
{\gamma[\gamma+(n-1)\lambda\psi]^2}>0.
\]
Consequently,
$\kappa^c>\bar\kappa(n)>\underline\kappa(n-1)$,
so the complete-network interval overlaps the binary intervals.
Together with the empty and weighted-star equilibria, these
configurations cover every $\kappa>0$.

\end{proof}

\subsection*{Weighted-star uniqueness: Proposition 4}
\begin{proof}
Parts (i)--(ii) follow from Lemma \ref{kappaStar}.
Solving its linear marginal condition gives
\begin{equation}\label{app:star-weight}
g_s=
\frac{\gamma}{c\psi^2\beta^2}
\left[nr^x\beta\psi-
\frac{\gamma^2\kappa}{\zeta^2(\gamma-c)}\right].
\end{equation}
This is differentiable wherever $0<g_s<1$ and $0<\beta<\lambda$.

For part (iii), $nr^x>\gamma/2$ means $\beta<\gamma/2$.
At every strict equilibrium, reserves are in $(0,\zeta\beta/\gamma]$.
On that interval
\[
\frac{d}{dz}\{v'(\psi z)\psi z\}
=\frac{\lambda\psi}{\gamma}
[\zeta(\gamma-\beta)-2\psi cz]>0.
\]
For the last sign, the bracket at the largest feasible $z$ is
strictly greater than
$\zeta(\gamma-\beta)(1-2\beta/\gamma)>0$,
using $c=\gamma-\lambda<\gamma-\beta$ and $\psi\le1$.
Therefore any full link in a strict equilibrium would satisfy
\[
\kappa\le v'(y_i)\psi z_j
\le v'(\psi z_j)\psi z_j
\le v'(\psi z_C)\psi z_C=\kappa_1,
\]
contradicting $\kappa>\kappa_1$.
Without full links, Lemma \ref{OneWeightedLink} allows at most
one positive outgoing link per organization. By Proposition
\ref{CCP EQ}, every strict equilibrium admits a complete
core-periphery partition with no links from the core to the
periphery. If the associated undirected graph is not complete
and the core contains at least two organizations, each peripheral
organization must therefore link to at least two core organizations,
contradicting the outgoing-link restriction.

A complete associated undirected graph requires at least
$n(n-1)/2$ positive directed links. For $n\ge4$, this exceeds
the maximum of $n$ permitted by the outgoing-link restriction.
For $n=3$, completeness requires exactly three directed links,
one connecting each pair, with one outgoing link per organization.
Up to relabeling, these form the cycle
$1\to2$, $2\to3$, and $3\to1$.
Since the reverse links are absent, Lemma \ref{Upward Linking}
requires, respectively, $z_2>z_3,z_3>z_1, z_1>z_2$, a contradiction.

The empty network is also excluded because $\kappa<\kappa_0$.
The remaining configuration therefore has one core organization,
with links from every peripheral organization to the center and
no other links. Since full links are excluded, this is a weighted
star. Lemma \ref{kappaStar} gives a common peripheral link weight
$g_s\in(0,1)$, uniquely determined by \eqref{app:star-weight};
the reserve best responses then uniquely determine reserve capacities.
Any organization may be the center, so the weighted star is the
unique strict Nash equilibrium up to relabeling. 
\end{proof}

\subsection*{Comparative statics: Propositions 5--6}
\begin{proof}[Proof of Proposition 5]
All derivatives are evaluated at parameter values for which a strict
weighted-star equilibrium exists, holding the remaining primitive
parameters fixed. Substituting \eqref{app:star-weight} into the expressions for reserve
capacity gives
\begin{align}
z_C&=\frac{\zeta\beta}{\gamma},&
z_P&=\frac{\zeta(c-nr^x)}{c}
+\frac{\gamma\kappa}{c\zeta\psi\beta}.
\label{app:star-reserves}
\end{align}
Consequently
\begin{align*}
z_{C,r^x}&=-\frac{\zeta n}{\gamma}<0,&
z_{C,\gamma}&=\frac{\zeta nr^x}{\gamma^2}>0,\\
z_{P,r^x}&=\frac{n}{c}
\left[\frac{\gamma\kappa}{\zeta\psi\beta^2}-\zeta\right],&
z_{P,r^xr^x}&=\frac{2n^2\gamma\kappa}{c\zeta\psi\beta^3}>0,\\
z_{P,\gamma}&=-\frac{nr^x\kappa}{c\zeta\psi\beta^2}<0.
\end{align*}
Define the threshold
\begin{equation}\label{app:turning}
\overline{r^x}=\frac1n
\left[\gamma-\sqrt{\frac{\gamma\kappa}{\zeta^2\psi}}\right].
\end{equation}
Since $\beta=\gamma-nr^x>0$, the expression for $z_{P,r^x}$
shows that
\[
z_{P,r^x}\ge0
\quad\Longleftrightarrow\quad
\beta^2\le\frac{\gamma\kappa}{\zeta^2\psi}
\quad\Longleftrightarrow\quad
r^x\ge\overline{r^x}.
\]
It remains to locate this threshold. A weighted-star equilibrium
requires $\kappa<\kappa_0$. Moreover, for $c<nr^x<\gamma$,
\[
\frac{\zeta^2\psi(\gamma-c)^2}{\gamma}-\kappa_0
=
\frac{\zeta^2\lambda\psi}{\gamma^2}
\left[\gamma\lambda-nr^x(\gamma-nr^x)\right]
=
\frac{\zeta^2\lambda\psi}{\gamma^2}
\left[\lambda(\gamma-nr^x)+nr^x(nr^x-c)\right]>0.
\]
Hence
$\kappa<\zeta^2\psi(\gamma-c)^2/\gamma$. Together with
$\kappa>0$, this implies
\[
0<\sqrt{\frac{\gamma\kappa}{\zeta^2\psi}}<\gamma-c,
\]
and therefore
$c/n<\overline{r^x}<\gamma/n$. The threshold
$\overline{r^x}$ need not itself correspond to a parameter value at
which a weighted-star equilibrium exists; the derivative comparison
applies wherever such an equilibrium exists.
\end{proof}

\begin{proof}[Proof of Proposition 6]
For the center, $y_C=0$, so the claim follows from the strict
inequalities established in the proof of Proposition \ref{CS_Star}.
For a peripheral organization,
\begin{equation}\label{app:available}
z_P+y_P=\zeta-\frac{\gamma\kappa}{\zeta\psi(\gamma-c)\beta}.
\end{equation}
Its derivatives are
\[
\frac{\partial(z_P+y_P)}{\partial r^x}
=-\frac{n\gamma\kappa}{\zeta\psi(\gamma-c)\beta^2}<0,\qquad
\frac{\partial(z_P+y_P)}{\partial\gamma}
=\frac{(\gamma^2-cnr^x)\kappa}
{\zeta\psi(\gamma-c)^2\beta^2}>0.
\]
\end{proof}

We record two additional comparative statics that help interpret the
preceding results. Proposition \ref{Prop: CS_Star_ProbRunningOut}
concerns total available reserve capacity, $z_i+y_i$. Physical aggregate
reserve capacity instead equals
\[
Z=z_C+(n-1)z_P.
\]
Since $Z$ measures the physical stock of reserve capacity, it counts
each organization's reserves only once; accessible capacity represents
access to reserves already included in another organization's $z_j$.
The derivatives of $Z$ are
\begin{align}
Z_{r^x}&=-\frac{\zeta n}{\gamma}
+\frac{n(n-1)}c
\left[\frac{\gamma\kappa}{\zeta\psi\beta^2}-\zeta\right],
\label{app:aggregate}\\
Z_\gamma&=\frac{\zeta nr^x}{\gamma^2}
-\frac{(n-1)nr^x\kappa}{c\zeta\psi\beta^2}.
\nonumber
\end{align}
The first expression yields the threshold characterized in
Corollary \ref{cor:aggregate-vulnerability}. The sign of $Z_\gamma$
is ambiguous: the center's reserve capacity increases with $\gamma$,
while peripheral reserve capacity decreases, so the aggregate effect
depends on their relative magnitudes.

\begin{proof}[Proof of Corollary \ref{cor:aggregate-vulnerability}]
From \eqref{app:aggregate},
\[
Z_{r^x}\ge0
\quad\Longleftrightarrow\quad
(\gamma-nr^x)^2
\le
\frac{(n-1)\gamma^2\kappa}
{\zeta^2\psi[\gamma(n-1)+c]}.
\]
Since $\beta=\gamma-nr^x>0$ along a strict weighted-star equilibrium,
this is equivalent to
\[
r^x\ge
\frac{\gamma}{n}
\left[
1-
\sqrt{
\frac{(n-1)\kappa}
{\zeta^2\psi[\gamma(n-1)+c]}
}
\right]
=r_Z^x.
\]
Proposition \ref{Prop: CS_Star_ProbRunningOut} gives
$\partial(z_i+y_i)/\partial r^x<0$ for every $i\in N$, which proves
the remaining claim.
\end{proof}

The negative response of peripheral reserve capacity to $\gamma$ is
not specific to endogenous network adjustment. Holding the star weight
fixed at $g$ gives
\[
\left.z_{P,\gamma}\right|_g
=\frac{\zeta}{\gamma^3}
[nr^x\gamma(1-\psi g)+c\psi g(2nr^x-\gamma)],
\]
which can be negative.

\subsection*{Binary multiple-core comparison: Proposition 7}

Here $N_c(r^x)$ denotes the core sizes $1\le m\le n-1$ sustained by
the strict binary complete core-periphery configurations characterized
in Lemma \ref{app:binary-ccp}. This correspondence may be empty and,
by definition, excludes the empty network, the complete network, and
weighted configurations.
\begin{proof}[Proof of Proposition 7]
For part (i), hold the binary configuration $\mathbf g$ fixed.
The expressions in \eqref{app:binary-reserves} show that both core
and peripheral reserve capacities are proportional to
$\beta=\gamma-nr^x$. Hence increasing $r^x$ reduces every
organization's reserve capacity while its role and the network remain
unchanged. For part (ii), both reserve-capacity expressions in
\eqref{app:binary-reserves} strictly decrease in $m$ at fixed
$\beta>0$. The comparison therefore applies only to organizations that retain
the same role across the two configurations.

For part (iii), assume
\[
\frac{\gamma+c}{2n}<\tilde r^x\le r^x<\frac{\gamma}{n}
\]
and that both $N_c(\tilde r^x)$ and $N_c(r^x)$ are nonempty.
Since $\tilde r^x\le r^x<\gamma/n$ and
$\tilde r^x>(\gamma+c)/(2n)$,
\[
0<\gamma-nr^x\le\gamma-n\tilde r^x
<\gamma-\frac{\gamma+c}{2}
=\frac{\gamma-c}{2}
=\frac{\lambda}{2}.
\]
Thus, the corresponding values of $\beta=\gamma-nr^x$ lie in
$(0,\lambda/2)$. Making the dependence explicit and differentiating \eqref{app:upper} and \eqref{app:lower} gives
\begin{align*}
\frac{\partial\bar\kappa(m,\beta)}{\partial\beta}
&=
\frac{\zeta^2\lambda\psi}
{\gamma[\gamma+(m-1)\lambda\psi]^2}
\left[
\gamma[\gamma+(m-1)\lambda\psi]
-2\beta(\gamma+\gamma m\psi-\lambda\psi)
\right],\\
\frac{\partial\underline\kappa(m,\beta)}{\partial\beta}
&=
\frac{\zeta^2\lambda\psi(\gamma-\lambda\psi)}
{\gamma[\gamma+(m-1)\lambda\psi]^2}
\left[
\gamma+(m-1)\lambda\psi
-2\beta(1+(m-1)\psi)
\right].
\end{align*}
For $\beta<\lambda/2$,
\[
\gamma[\gamma+(m-1)\lambda\psi]
-2\beta(\gamma+\gamma m\psi-\lambda\psi)
>
\gamma[\gamma+(m-1)\lambda\psi]
-\lambda(\gamma+\gamma m\psi-\lambda\psi)
=
(\gamma-\lambda)(\gamma-\lambda\psi)>0,
\]
and
\[
\gamma+(m-1)\lambda\psi
-2\beta(1+(m-1)\psi)
>
\gamma+(m-1)\lambda\psi
-\lambda(1+(m-1)\psi)
=
\gamma-\lambda>0.
\]
Hence both thresholds are strictly increasing in $\beta$ on
$(0,\lambda/2)$. Both thresholds decrease with $m$, as already proved.

Write
\[
\beta_L=\gamma-nr^x\le
\beta_H=\gamma-n\tilde r^x,
\]
and make the dependence of the thresholds on $\beta$ explicit below.
Take arbitrary
$a\in N_c(r^x)$ and $b\in N_c(\tilde r^x)$.
If $a\le b$, then
$\max\{a,b\}=b\in N_c(\tilde r^x)$ and
$\min\{a,b\}=a\in N_c(r^x)$.
If $a>b$, monotonicity in $m$ and $\beta$ gives
\[
\underline\kappa(a,\beta_H)
\le
\underline\kappa(b,\beta_H)
\le\kappa,
\qquad
\bar\kappa(a,\beta_H)
\ge
\bar\kappa(a,\beta_L)
\ge\kappa,
\]
so $a\in N_c(\tilde r^x)$. Likewise,
\[
\underline\kappa(b,\beta_L)
\le
\underline\kappa(b,\beta_H)
\le\kappa,
\qquad
\bar\kappa(b,\beta_L)
\ge
\bar\kappa(a,\beta_L)
\ge\kappa,
\]
so $b\in N_c(r^x)$. Since $a$ and $b$ were arbitrary, this proves
the stated strong set order, including threshold equalities.
\end{proof}

For completeness, consider the response to $\gamma$ while holding a
binary configuration with $m$ core organizations fixed. We have
\begin{align*}
\frac{\partial z_C(m)}{\partial\gamma}
&=
\frac{\zeta[nr^x(1+(m-1)\psi)-(m-1)c\psi]}
{[\gamma+(m-1)(\gamma-c)\psi]^2}>0,\\
\frac{\partial z_P(m)}{\partial\gamma}
&=
\left(1-\psi+\frac{c\psi}{\gamma}\right)
\frac{\partial z_C(m)}{\partial\gamma}
-\frac{c\psi z_C(m)}{\gamma^2}.
\end{align*}
The numerator of the first derivative can be written as $nr^x+(m-1)\psi(nr^x-c)>0$, where the inequality follows from $nr^x>c$, $m\ge1$, and $\psi>0$. By contrast, the maintained assumptions do not determine the sign of $\partial z_P(m)/\partial\gamma$.
\subsection*{Equilibrium under subsidies}

The planner's objective is the stated fiscal and shortage-loss
criterion, without adding relationship costs or access costs:
\begin{equation}\label{app:exact-objective}
W(s)=\sum_{i=1}^n\left[
r^x(w_i-z_i)-sz_i-
\frac{\gamma}{2n\zeta}(\zeta-z_i-y_i)_+^2\right].
\end{equation}
\begin{lem}\label{app:subsidy-equivalence}
Maintain the assumptions of Lemma \ref{PayoffDevEndoNet}. For $s\ge0$, write
\[
\hat u_i(s)=\hat u_i+sz_i,
\qquad
u_i(s)=u_i+n\zeta sz_i.
\]
Then:
\begin{enumerate}[label=(\roman*)]
\item
For $0\le s<\rx$, the original subsidized game and the
auxiliary game have identical joint best responses,
Nash equilibria, and strict Nash equilibria.
Every joint best response satisfies $z_i+y_i<\zeta$.

\item
For $0\le s<\rx$ and fixed links, the original reserve
best response is \eqref{eq:subsidy-br}.
It coincides with the auxiliary reserve response for every
accessible capacity when $n(\rx-s)\ge c$.
If $0<n(\rx-s)<c$, the two responses coincide if and only if
\[
y_i\le\frac{\zeta n(\rx-s)}{c}.
\]

\item
In the original game, at $s=\rx$ the joint best responses
are $(z_i,\mathbf0)$ with
$z_i\in[\zeta,w_i]$. For $s>\rx$, the unique joint best
response is $(w_i,\mathbf0)$.
With links fixed, the corresponding capacity reserve best-response
sets are $[\zeta,w_i]$ and $\{w_i\}$, respectively.
\end{enumerate}
\end{lem}

\begin{proof}
For $0\le s<\rx$,
\[
\rx(w_i-z_i)+sz_i=(\rx-s)(w_i-z_i)+sw_i.
\]
The term $sw_i$ is independent of the organization's choices.
Since $\rx-s>0$ and all other assumptions are unchanged,
Lemma \ref{PayoffDevEndoNet} applies with $\rx$ replaced by
$\rx-s$. The corresponding auxiliary payoff is $u_i(s)$:
the substitution replaces $\beta$ by $\gamma-n(\rx-s)$
while leaving $\lambda$ and $\kappa$ unchanged.
This proves (i).

Applying Lemma \ref{PayoffDevFixNet} with the same
substitution proves the equivalence conditions in (ii).
Substitution in \eqref{app:exact-br} gives
\eqref{eq:subsidy-br}. Every entry in that maximum is
strictly below $\zeta\le w_i$, so the upper resource bound
does not bind.

At $s=\rx$, ordinary-use return plus subsidy income equals
$\rx w_i$, independently of reserve holdings.
Because $c>0$, expected emergency loss is zero when $z_i\ge\zeta$. If links are chosen endogenously,
positive relationship costs additionally require
$\mathbf g_i=\mathbf0$ at a best response.
Thus every $z_i\in[\zeta,w_i]$ is optimal.
At $s>\rx$, ordinary-use return plus subsidy income is
strictly increasing in $z_i$; choosing $z_i=w_i$ maximizes
this return and eliminates emergency loss.
Endogenous outgoing links are again zero.
The same reserve choices apply when links are fixed. This proves (iii).
\end{proof}

\begin{lem}\label{app:high-subsidy-dominance}
\label{app:high-subsidy-dominance}
Suppose $0<n\rx<\gamma$. In the original subsidized game,
every pure Nash equilibrium at zero subsidy yields a
strictly higher value of the public authority's objective,
$W(s)$, than every pure
Nash equilibrium at any subsidy $s\ge\rx$.
The result holds both when the network is endogenous, without
requiring the linking-cost conditions in \eqref{cond}, and also when
any given network is held fixed across subsidies.
\end{lem}
\begin{proof}
We first obtain a lower bound on $W(0)$ that holds at every
pure equilibrium. Since $0<nr^x<\gamma$ and $w_i\ge\zeta$,
each organization can choose reserves
$\zeta(1-nr^x/\gamma)\in(0,\zeta)$ while keeping its outgoing
links unchanged. This deviation is feasible whether the
network is endogenous or fixed. By \eqref{app:exact-loss},
access to others weakly reduces the expected emergency loss
relative to having no access at the same reserve level.
Equilibrium optimality therefore implies
\[
\hat u_i(0)+\tilde\kappa\sum_jg_{i,j}
\ge r^x(w_i-\zeta(1-nr^x/\gamma))
-\frac{\gamma}{2n\zeta}(\zeta-\zeta(1-nr^x/\gamma))^2.
\]

At zero subsidy, $W(0)$ and the sum of organizations' original
payoffs contain the same ordinary activity returns and expected
shortage losses. The original payoffs additionally deduct
relationship and expected access costs, which the authority
excludes. Relationship costs have already been added back
on the left-hand side of the preceding inequality. Summing
over organizations and adding back the remaining nonnegative
expected access costs therefore gives
\begin{equation}\label{app:zero-subsidy-bound}
W(0)\ge r^x\sum_iw_i-\zeta nr^x+\frac{\zeta(nr^x)^2}{2\gamma}.
\end{equation}

We next obtain an upper bound on the authority's objective
at subsidies $s\ge r^x$. The exact best responses established
above imply $z_i\in[\zeta,w_i]$ at $s=r^x$ and $z_i=w_i$
at $s>r^x$, whether the network is endogenous or fixed. Thus every organization
holds at least $\zeta$, eliminating shortages because emergency
needs are bounded above by $\zeta$. Since
$\sum_i z_i\ge n\zeta$ and $r^x+s\ge2r^x$,
\[
W(s)=r^x\sum_iw_i-(r^x+s)\sum_i z_i
\le r^x\sum_iw_i-2\zeta nr^x.
\]

The lower bound in \eqref{app:zero-subsidy-bound} exceeds
this upper bound by
\[
\zeta nr^x+\frac{\zeta(nr^x)^2}{2\gamma}>0.
\]
Hence every pure equilibrium at zero subsidy yields a strictly
higher value of the authority's objective than every pure
equilibrium at any $s\ge r^x$. The argument applies both to
endogenous networks and to any network held fixed across
subsidies, without using \eqref{cond} or imposing an
equilibrium selection.
\end{proof}

Throughout the policy analysis, maintain $c<nr^x<\gamma$ and
the linking-cost conditions \eqref{cond}. Define the threshold
expressions for every  $s$ by
\begin{align}
\kappa_0(s)&=
\frac{\zeta^2\psi(\gamma-c)n(r^x-s)
[\gamma-n(r^x-s)]}{\gamma^2},
\label{app:policy-k0}\\
\kappa_1(s)&=
\frac{\zeta^2\psi(\gamma-c)[\gamma-n(r^x-s)]
\bigl[\gamma n(r^x-s)-\psi c[\gamma-n(r^x-s)]\bigr]}
{\gamma^3}.
\label{app:policy-k1}
\end{align}
Both expressions are strictly concave  in $s$.
We define these for all $s$ to state the
linking-cost conditions. This does not imply, however, that a
weighted-star equilibrium exists at every subsidy.
The linking-cost conditions \eqref{cond} require
$\kappa>\kappa_1(s)$ for all $s\ge0$ and
$\kappa>\kappa_0(s)$ for all $s\ge r^x-c/n$.

\begin{lem}\label{app:policy-envelope}
Under the maintained assumptions and the linking-cost conditions
\eqref{cond}, for every $0\le s<r^x$:
\begin{enumerate}[label=(\roman*)]
\item No pure Nash equilibrium contains a full-weight link.
\item If $\kappa\ge\kappa_0(s)$, the empty configuration, with
$z_i=\zeta[\gamma-n(r^x-s)]/\gamma$ for every $i$, is the
unique pure Nash equilibrium and it is strict.
\item If $\kappa<\kappa_0(s)$, necessarily $s<r^x-c/n$, and
the weighted star of Lemma \ref{kappaStar} is the unique strict
Nash equilibrium up to relabeling.
\end{enumerate}
\end{lem}

\begin{proof}
Fix $0\le s<r^x$. By Lemma \ref{app:subsidy-equivalence}, we
may consider the auxiliary game. Let
$\alpha=\zeta[\gamma-n(r^x-s)]/\gamma$.
Since $0<n(r^x-s)<\gamma$, we have $0<\alpha<\zeta$.
The reserve best response
$z_i=\max\{0,\alpha-\lambda y_i/\gamma\}$, together with
$y_i\ge0$ and $\zeta\le w_i$, therefore implies
$0\le z_i\le\alpha<\zeta\le w_i$ at every equilibrium.
Write $v$ for the value function \eqref{app:constrained-value} with $\beta$
replaced by $\gamma-n(r^x-s)$. Suppose a Nash equilibrium contains a full-weight link
$g_{i,j}=1$. Holding the other organizations' choices fixed,
organization $i$ can reduce this weight and adjust its reserves.
Such a deviation cannot increase its payoff at equilibrium.
Therefore, $v'(y_i)\psi z_j-\kappa\ge0$. Moreover, $y_i\ge\psi z_j$ and $v'$ is decreasing, so
$v'(y_i)\le v'(\psi z_j)$. Since $\psi z_j\ge0$, it follows that
\begin{equation}\label{app:full-link-bound}
\kappa\le v'(y_i)\psi z_j
\le v'(\psi z_j)\psi z_j.
\end{equation}
This requires $z_j>0$. At accessible capacity $\psi z_j$,
the reserve optimum is positive:
\[
\alpha-\frac{\lambda\psi}{\gamma}z_j
\ge\alpha\left(1-\frac{\lambda\psi}{\gamma}\right)>0.
\]
Since $z_j\le\alpha$ and $\lambda\psi<\gamma$, the auxiliary
reserve best response at accessible capacity $\psi z_j$ is
at least $\alpha(1-\lambda\psi/\gamma)>0$. We can therefore
compute $v'(\psi z_j)$ using the formula derived for positive
reserve holdings. 

We now show that $v'(\psi z_j)\psi z_j<\kappa$, contradicting
\eqref{app:full-link-bound}. The maintained assumptions and
$z_j\le\alpha$ imply
\begin{align*}
0&<\frac{\gamma-nr^x}{\gamma}<1-\frac{c}{\gamma},\\
\frac{\gamma-nr^x}{\gamma}
&\le\frac{\gamma-n(r^x-s)}{\gamma}<1,\\
0&\le\frac{z_j}{\zeta}
\le\frac{\gamma-n(r^x-s)}{\gamma},
\end{align*}
and
\[
\frac{v'(\psi z_j)\psi z_j}{\zeta^2\lambda\psi}
=
\frac{z_j}{\zeta}
\left(
1-\frac{\gamma-n(r^x-s)}{\gamma}
-\frac{c}{\gamma}\psi\frac{z_j}{\zeta}
\right).
\]
The two parts of \eqref{cond} imply
\begin{align*}
\frac{\kappa}{\zeta^2\lambda\psi}
&>q\left[1-\left(1+\frac{c}{\gamma}\psi\right)q\right]
&&\text{for every }q\ge\frac{\gamma-nr^x}{\gamma},\\
\frac{\kappa}{\zeta^2\lambda\psi}
&>q(1-q)
&&\text{for every }q\ge1-\frac{c}{\gamma}.
\end{align*}
If $\frac{z_j}{\zeta}\ge\frac{\gamma-nr^x}{\gamma}$, then
$\frac{\gamma-n(r^x-s)}{\gamma}\ge\frac{z_j}{\zeta}$ gives
\begin{align*}
\frac{z_j}{\zeta}
\left(
1-\frac{\gamma-n(r^x-s)}{\gamma}
-\frac{c}{\gamma}\psi\frac{z_j}{\zeta}
\right)
&\le
\frac{z_j}{\zeta}
\left[
1-\left(1+\frac{c}{\gamma}\psi\right)\frac{z_j}{\zeta}
\right]\\
&<\frac{\kappa}{\zeta^2\lambda\psi}.
\end{align*}
If $\frac{z_j}{\zeta}<\frac{\gamma-nr^x}{\gamma}$, the
expression is at most
\[
\frac{z_j}{\zeta}
\left(
1-\frac{\gamma-nr^x}{\gamma}
-\frac{c}{\gamma}\psi\frac{z_j}{\zeta}
\right).
\]
When
$\frac{\gamma-nr^x}{\gamma}
\le\left(1+2\frac{c}{\gamma}\psi\right)^{-1}$,
the preceding expression is nondecreasing in $z_j/\zeta$ on
$\left[0,\frac{\gamma-nr^x}{\gamma}\right]$,
so its value is at most
\[
\frac{\gamma-nr^x}{\gamma}
\left[
1-\left(1+\frac{c}{\gamma}\psi\right)
\frac{\gamma-nr^x}{\gamma}
\right]
<\frac{\kappa}{\zeta^2\lambda\psi}.
\]
Otherwise, its unrestricted maximum gives
\begin{align*}
\frac{z_j}{\zeta}
\left(
1-\frac{\gamma-nr^x}{\gamma}
-\frac{c}{\gamma}\psi\frac{z_j}{\zeta}
\right)
&\le
\frac{\left(1-\frac{\gamma-nr^x}{\gamma}\right)^2}
{4\frac{c}{\gamma}\psi}\\
&<
\frac{\frac{c}{\gamma}\psi}
{\left(1+2\frac{c}{\gamma}\psi\right)^2}\\
&<
\frac{c}{\gamma}\left(1-\frac{c}{\gamma}\right)
<
\frac{\kappa}{\zeta^2\lambda\psi}.
\end{align*}
The penultimate inequality follows from
\[
1-\frac{c}{\gamma}
>
\frac{\gamma-nr^x}{\gamma}
>
\left(1+2\frac{c}{\gamma}\psi\right)^{-1}
\]
and $\psi\le1$. The final inequality follows by substituting
$q=1-c/\gamma$ into
$\kappa/(\zeta^2\lambda\psi)>q(1-q)$.
Every case contradicts \eqref{app:full-link-bound}, proving (i).

For (ii), suppose $\kappa\ge\kappa_0(s)$ and fix opponents'
capacity reserves bounded above by $\alpha$. For any outgoing weights
with total $L=\sum_jg_{i,j}>0$, accessible capacity satisfies
$y\le\psi\alpha L$. Since $v'(0)>0$ and
$v'(0)\psi\alpha=\kappa_0(s)$, strict concavity gives,
whenever $y>0$,
\[
v(y)-\kappa L
<v(0)+v'(0)y-\kappa L\le v(0).
\]
If $y=0$, positive relationship cost also makes no links
strictly preferable. The unique best response is therefore
no links and reserves $\alpha$. Since every equilibrium
reserve is bounded above by $\alpha$, the empty configuration
is the unique equilibrium and is strict, including at
$\kappa=\kappa_0(s)$.

For (iii), $\kappa<\kappa_0(s)$ and the second part of
\eqref{cond} imply $s<r^x-c/n$, hence
$0<\gamma-n(r^x-s)<\lambda$.
The first part gives
$\kappa_1(s)<\kappa<\kappa_0(s)$, so Lemma \ref{kappaStar},
with $r^x$ replaced by $r^x-s$, supplies a strict
weighted-star equilibrium.

Part (i) excludes full-weight links, so Lemma
\ref{OneWeightedLink} implies that each organization has at
most one outgoing link in a strict equilibrium.
The remaining argument in the proof of Proposition
\ref{unique s}, using Proposition \ref{CCP EQ} and Lemma
\ref{Upward Linking}, then leaves only the empty network
or a weighted star.

Since $\kappa<\kappa_0(s)$, the empty network is not an
equilibrium. Lemma \ref{kappaStar} uniquely determines the
star's weight and reserve capacities, establishing uniqueness
among strict Nash equilibria up to relabeling.
\end{proof}

Let $g_s(s)$ denote the common weight of peripheral links
to the center when the selected equilibrium is a weighted
star, and set $g_s(s)=0$ when the network is empty.
In the weighted-star case, $g_s(s)$ is given by
\eqref{app:star-weight}, with $r^x$ replaced by $r^x-s$
and $\beta$ replaced by $\gamma-n(r^x-s)$.

If $\kappa<\max_{s\ge0}\kappa_0(s)$, let
$\underline s<\overline s$ be the two roots of
$\kappa_0(s)=\kappa$. By Lemma \ref{app:policy-envelope}, strict concavity of
$\kappa_0$, and the linking-cost conditions \eqref{cond},
the weighted star is the unique strict Nash equilibrium
up to relabeling for
\[
s\in(\underline s,\overline s)\cap[0,\infty),
\qquad 0<\overline s<r^x-c/n.
\]Otherwise, the equilibrium network is empty at every subsidy.
At each transition to the empty network, the star's link
weight tends to zero and its reserve capacity holdings converge to
those of the empty equilibrium. Hence $W(s)$ is continuous
for $0\le s<r^x$.

\subsection*{The optimal subsidy: Proposition 8}
For a star with fixed weight $g\in[0,1]$ and $0\le s<r^x$,
the following expression applies whenever the reserve
equilibrium satisfies $z_i+y_i\le\zeta$ for every organization.
Substituting the reserve choices into
\eqref{app:exact-objective} and suppressing the constant
$r^x\sum_iw_i$ gives
\begin{equation}\label{app:W-polynomial}
\begin{split}
W(s,g)=\frac{1}{2\gamma^3}\Big[
&n\gamma^2\{\zeta n(r^x-s)(r^x+3s)
-2\zeta(r^x+s)\gamma\}\\
&+2g\zeta(n-1)\gamma[\gamma-n(r^x-s)]
\{(r^x+s)\gamma-2cs\}\psi\\
&-\frac{c^2g^2\zeta(n-1)}n
[\gamma-n(r^x-s)]^2\psi^2
\Big].
\end{split}
\end{equation}
This expression applies throughout the selected weighted-star
interval, since Lemma \ref{app:subsidy-equivalence} ensures
$z_i+y_i<\zeta$ at every such equilibrium.

\begin{proof}[Proof of Proposition 8]
Lemma \ref{app:high-subsidy-dominance} shows that every
$s\ge r^x$ gives a strictly lower value than a zero subsidy,
independently of equilibrium selection at those subsidies.
It therefore suffices to consider $0\le s<r^x$.

Whenever the selected network is empty,
\begin{equation}\label{app:empty-derivative}
W_s(s,0)=-\frac{\zeta n}{\gamma}
[3ns+\gamma-nr^x]<0,
\end{equation}
where the inequality follows from $nr^x<\gamma$.
If no weighted star is selected, $W(s)$ is therefore strictly
decreasing on $[0,r^x)$, and the optimal subsidy is $s^*=0$.
Otherwise, the equilibrium network is empty for
$\overline s\le s<r^x$. Since $W(s)$ is strictly decreasing
on this interval, $W(s)<W(\overline s)$ for every
$s\in(\overline s,r^x)$.
Together with the exclusion of $s\ge r^x$, this reduces the
optimization problem to $[0,\overline s]$.
Continuity of $W(s)$ on this compact interval establishes
existence of an optimal subsidy.

If additionally $\kappa<\kappa_0(0)$, the selected network
is a weighted star for every $s\in[0,\overline s)$.
Substituting $g_s(s)$ into \eqref{app:W-polynomial} and
differentiating gives, for $0<s<\overline s$,\begin{equation}\label{app:curvature}
\begin{split}
\frac{d^2}{ds^2}W\bigl(s,g_s(s)\bigr)
={}&-n\zeta\left[\frac3\gamma+\frac{2(n-1)}c\right]\\
&-\frac{2n(n-1)\gamma(2nr^x-\gamma)\kappa}
{c\zeta\psi[\gamma-n(r^x-s)]^3}\\
&-\frac{3n(n-1)\gamma^3\kappa^2}
{\zeta^3(\gamma-c)^2\psi^2[\gamma-n(r^x-s)]^4}<0.
\end{split}
\end{equation}when $nr^x>\gamma/2$.
Strict concavity on $(0,\overline s)$ and continuity at
the endpoints imply strict concavity on $[0,\overline s]$,
so the maximizer on this interval is unique.
Every subsidy outside this interval has already been shown
to yield a strictly lower value than some subsidy within it.
The maximizer is therefore unique over all $s\ge0$.

To determine when the unique maximizer lies in $(0,\overline s)$,
write $V(s)=W(s,g_s(s))$ for the authority's payoff when link
weights adjust to the subsidy. We first rule out the upper endpoint.
Since $g_s(s)>0$ just below $\overline s$ and $g_s(\overline s)=0$,
its left derivative, which exists by \eqref{app:star-weight}, satisfies
$g_s'(\overline s^-)\le0$. By \eqref{app:empty-derivative} and
\eqref{app:Wg},
\[
V'(\overline s^-)
= W_s(\overline s,0)
  + W_g(\overline s,0)g_s'(\overline s^-) < 0.
\]
Thus a small reduction in the subsidy from $\overline s$ raises the
authority's payoff, so $s^*<\overline s$. By strict concavity of $V$
on $[0,\overline s]$, the optimum is therefore interior if and only if
the right derivative at zero is positive, that is, if and only if
\[
V'(0^+)
= W_s(0,g_s(0))
  + W_g(0,g_s(0))g_s'(0^+) > 0.
\]
The right derivative exists because the equilibrium is a weighted
star for all sufficiently small $s\ge0$, and its value is given by
\eqref{app:H} evaluated at $s=0$.
\end{proof}

\subsection*{Fixed weights and the subsidy comparison: Proposition 9}

\begin{proof}[Proof of Proposition \ref{prop:subsidy-comparison}]
For fixed $g\in[0,1]$ and $0\le s<\rx$, the reserve capacity best-responses
in \eqref{eq:subsidy-br} give
\[
z_C=\frac{\zeta[\gamma-n(\rx-s)]}{\gamma},
\qquad
y_P=\frac{\psi g\zeta[\gamma-n(\rx-s)]}{\gamma}.
\]
Peripheral organizations have enough own and accessible
reserves to meet every possible shock once the subsidy reaches
\begin{equation}\label{app:full-insurance}
s_H(g)=\rx-\frac{\gamma c\psi g}{n(\gamma+c\psi g)},
\end{equation}
where $s_H(0)=\rx$ and $s_H(g)>\rx-c/n>0$.
Equation \eqref{app:W-polynomial} applies for $0\le s<s_H(g)$
and, when $g>0$, also at $s=s_H(g)$.
For $0<s<s_H(g)$, differentiating twice with respect to $s$,
holding $g$ fixed, gives
\[
W_{ss}(s,g)=-\frac{n\zeta}{\gamma}
\left[3+(n-1)\left\{
2\left(1-\frac{(\gamma-c)\psi g}{\gamma}\right)
+\left(1+\frac{c\psi g}{\gamma}\right)^2
\right\}\right]<0.
\]
As the subsidy approaches $s_H(g)$ from below, expected unmet
emergency needs among peripheral organizations tend to zero.
Using $z_P\ge0$ and $\partial z_P/\partial s>0$ from below gives
\[
W_s(s_H(g)^-,g)
\le-\zeta+\frac{n\zeta}{\gamma}[\rx-3s_H(g)]<0.
\]
For $s_H(g)<s<\rx$, the peripheral reserve response is
$z_P=\zeta[1-n(\rx-s)/c]$. Peripheral organizations can meet every possible shock,
while the center still faces a positive probability of
unmet emergency needs. Differentiating \eqref{app:exact-objective} gives
\[
W_s(s,g)=-z_C-(n-1)z_P-\frac{2n\zeta s}{\gamma}
-(\rx+s)\frac{n\zeta(n-1)}{c}<0.
\]
For $g>0$, reserve holdings vary continuously through
$s_H(g)$, so $W(s,g)$ is continuous at this threshold.
Together with Lemma \ref{app:high-subsidy-dominance},
these observations establish a unique
$s_F(g)\in[0,s_H(g))$ for every $g\in[0,1]$.
In particular, \eqref{app:empty-derivative} implies $s_F(0)=0$.

Since $s_H(g)>\rx-c/n$ for every $g\in[0,1]$,
\eqref{app:W-polynomial} applies throughout
$0\le s\le\rx-c/n$, $0\le g\le1$. Differentiation yields
\begin{align}
W_g(s,g)
={}&\frac{\zeta(n-1)\psi[\gamma-n(\rx-s)]}{n\gamma^3}
\Big[n\gamma\{(\rx+s)\gamma-2cs\}\notag\\
&\hspace{3cm}-c^2g\psi[\gamma-n(\rx-s)]\Big]>0,
\label{app:Wg}\\
W_{sg}(s,g)
={}&\frac{\zeta(n-1)\psi}{\gamma^3}
\Big[\gamma\{2c(n\rx-2ns-\gamma)+\gamma(2ns+\gamma)\}\notag\\
&\hspace{3cm}-2c^2g\psi[\gamma-n(\rx-s)]\Big]>0.
\label{app:Wsg}
\end{align}
The expressions inside square brackets decrease with $g\psi$
and have constant slopes in $s$. Their minima over
$0\le s\le\rx-c/n$ therefore occur at an endpoint.
For \eqref{app:Wg} and \eqref{app:Wsg}, setting $g\psi=1$
and checking $s=0,\rx-c/n$ gives the respective strict
lower bounds $c(\gamma^2-c\gamma+c^2)>0$
and $\gamma^3-2\gamma^2c+2c^3$.
The latter is positive because
\[
\gamma^3-2\gamma^2c+2c^3
=(\gamma-c)^3+c\left(\gamma-\frac32c\right)^2
+\frac34c^3>0.
\]

Proposition \ref{prop:subsidy-existence} gives a unique
$s^*\in[0,\overline s]$, and its proof establishes strict
concavity of $W(s,g_s(s))$ on this interval.
If $s_F(g)\ge\overline s$, then $s^*\le s_F(g)$ directly.
Otherwise, $g_s$ is differentiable at $s_F(g)$, using
the right derivative when $s_F(g)=0$.

For part (i), optimality at fixed $g$ gives
$W_s(s_F(g),g)\le0$, with equality if $s_F(g)>0$.
By \eqref{app:Wsg} and $g_s(s_F(g))\le g$,
$W_s(s_F(g),g_s(s_F(g)))\le0$.
Equation \eqref{app:Wg} and $g_s'(s_F(g))\le0$ then imply
that the total derivative of $W(s,g_s(s))$ at $s_F(g)$
is nonpositive. Strict concavity yields $s^*\le s_F(g)$,
including $s^*=0$ when $s_F(g)=0$.

For part (ii), $0<s_F(g)<\overline s$ implies $W_s(s_F(g),g)=0$.
If $0<s_F(g)<\overline s$, then $W_s(s_F(g),g)=0$.
The reverse weight inequality and $g_s'(s_F(g))\ge0$,
together with \eqref{app:Wg} and \eqref{app:Wsg}, make the
total derivative nonnegative. Strict concavity therefore
gives $s^*\ge s_F(g)$.
\end{proof}

The sufficient condition discussed after Proposition
\ref{prop:subsidy-comparison} follows by differentiating
the equilibrium link weight:
\[
\operatorname{sgn}g_s'(s)=\operatorname{sgn}\left\{
\frac{2\gamma^2\kappa}{\zeta^2(\gamma-c)}
-\gamma\psi[\gamma-n(\rx-s)]\right\}.
\]
The expression in braces is decreasing in $s$. Hence,
\[
\kappa<\bar\kappa\equiv
\frac{\zeta^2(\gamma-c)\psi(\gamma-n\rx)}{2\gamma}
\]
ensures $g_s'(s)<0$ throughout $0\le s<\overline s$,
with the derivative at zero taken from the right.
Moreover, $n\rx>\gamma/2$ implies
$\bar\kappa<\kappa_0(0)$. The restriction
$\kappa<\bar\kappa$ must hold together with the maintained
linking-cost conditions \eqref{cond}.

\subsection*{The shortage-cost comparative static: Proposition 10}
\begin{proof}
Consider an optimum satisfying $0<s^*(\gamma)<\overline s$.
The strict inequalities defining the weighted-star equilibrium
hold in a neighborhood of this optimum. The explicit equilibrium
formulas therefore make $W(s,\gamma)$ twice continuously
differentiable in this region. Its derivatives incorporate the adjustment
of both reserve holdings and link weights.

Holding the remaining primitives fixed, substitute the subsidized
link weight from \eqref{app:star-weight} into
\eqref{app:W-polynomial} and differentiate to obtain
\begin{equation}\label{app:H}
\begin{split}
W_s(s,\gamma)
={}&-n\zeta\left[
1-\frac{\rx-3s}{\gamma}+\frac{2(n-1)s}{c}\right]\\
&+\frac{(n-1)\gamma(2n\rx-\gamma)\kappa}
{c\zeta\psi[\gamma-n(\rx-s)]^2}\\
&+\frac{(n-1)\gamma^3\kappa^2}
{\zeta^3\psi^2(\gamma-c)^2[\gamma-n(\rx-s)]^3}.
\end{split}
\end{equation}
Differentiating with respect to $\gamma$ and collecting terms gives
\begin{equation}\label{app:Hgamma}
\begin{split}
W_{s\gamma}(s,\gamma)+\frac{W_s(s,\gamma)}{\gamma}
={}&-\frac{n\zeta[c+2(n-1)s]}{c\gamma}\\
&-\frac{(n-1)\kappa}
{c\zeta\psi[\gamma-n(\rx-s)]^3}\\
&\quad\times\Big\{
\gamma[\gamma-n(\rx-s)]
+2n(\rx-s)(2n\rx-\gamma)\Big\}\\
&-\frac{(n-1)\gamma^2\kappa^2}
{\zeta^3\psi^2(\gamma-c)^3[\gamma-n(\rx-s)]^4}\\
&\quad\times\Big\{
(\gamma+c)[\gamma-n(\rx-s)]
+3n(\rx-s)(\gamma-c)\Big\}.
\end{split}
\end{equation}
For $0<s<\overline s$, we have
$0<n(\rx-s)<n\rx<\gamma$.
Together with $2n\rx>\gamma$ and $\gamma>c$, this makes
every term on the right-hand side strictly negative.
At the optimum, $W_s(s^*(\gamma),\gamma)=0$, so
\eqref{app:Hgamma} implies
$W_{s\gamma}(s^*(\gamma),\gamma)<0$.
Moreover, \eqref{app:curvature} gives
$W_{ss}(s^*(\gamma),\gamma)<0$.
The implicit function theorem therefore yields
\[
\frac{ds^*(\gamma)}{d\gamma}
=-\frac{W_{s\gamma}(s^*(\gamma),\gamma)}
{W_{ss}(s^*(\gamma),\gamma)}<0.
\]
Strict concavity ensures that the resulting local stationary
point remains the unique optimum.
\end{proof}
\end{document}